\documentclass[3p,11pt,authoryear]{elsarticle}  %
\usepackage{setspace}
\input{setup.tex}
\usepackage{hypbmsec}

\begin{document}

\begin{frontmatter}

\title{Scheduling long-haul battery-electric trucks: conditions for efficient operation}

\author[indokaddress]{Steffen J.S. Bakker\corref{cor}} 
            \ead{steffen.bakker@ntnu.no}
            \author[indokaddress]{Mostafa Mohammadi}
            \author[indokaddress]{Magnus Stålhane}
            \author[indokaddress]{Johan Stafseng}
            \author[sintefaddress]{Odd André Hjelkrem}

		\cortext[cor]{Corresponding author}
		\address[indokaddress]{Department of Industrial Economics and Technology Management, Norwegian University of Science and Technology, Alfred Getz veg 3, NO-7491 Trondheim, Norway}
        \address[sintefaddress]{Department of Mobility, SINTEF Community - Trondheim, Norway}

\begin{abstract}
Charging requirements can extend route durations and affect the operational viability of battery-electric trucks in long-haul freight transport. This paper investigates the conditions under which battery-electric trucks can complete multi-day long-distance routes with durations close to those of diesel trucks. We jointly optimize charging, mandatory breaks, and daily rests along prescribed routes. The problem is formulated as a resource-constrained shortest path problem and solved using an exact labeling algorithm that jointly models battery dynamics and driver regulations. We develop a set of benchmark instances representing different route structures, informed by interviews with freight operators. We evaluate our approach on these instances under scenarios with different vehicle characteristics and charging conditions.
At the base settings, representing current vehicle technology and planned charging infrastructure, the mean increase in route duration relative to diesel is 1.46\%. When charging during daily rests is not possible, this penalty increases to 5.56\%. Partial charging provides modest but consistent time savings over full charging. A driver-inspired heuristic produces feasible schedules for all instances, but route durations are on average 4.66\% longer than those computed by the labeling algorithm. Sensitivity analyses show that higher energy consumption, lower charging power, and wider station spacing can substantially increase time penalties. The results demonstrate that long-distance electric trucking can approach diesel route durations, but maintaining this performance requires careful planning and alignment between vehicle capabilities, charging opportunities, and driver schedules.
\end{abstract}

\begin{keyword}
Battery-electric trucks; Long-haul freight; Driver scheduling; Charging synchronization; Resource-constrained shortest path; Labeling algorithm.
\end{keyword}

\end{frontmatter}


\section{Introduction}
\label{sec:Intro}

Battery-electric trucks (BETs) are increasingly being adopted in urban and regional distribution, while developments in battery and charging technology are also making long-haul operations more viable \citep{shoman2023battery}. %
For trucking companies, an important consideration is how charging affects the time required to complete a route. Additional time can delay deliveries and reduce vehicle availability for subsequent assignments. Understanding the conditions under which electric trucks can maintain route durations close to those of diesel trucks is therefore relevant to planning long-haul operations and charging infrastructure.

A defining feature of long-haul trucking is that operations are constrained by Hours-of-Service (HoS) regulations. These regulations limit driving and working time and require drivers to take breaks and daily rests \citep{goel2017exact}. For BETs, schedules must also account for the energy needed to complete each leg and the time needed to recharge.  Synchronizing charging with mandatory breaks and daily rests can reduce the time that charging adds to the route.

On multi-day routes, daily rests offer longer charging opportunities than breaks, provided the truck can reach a suitable charging station before the driver must rest. Between daily rests, the truck must have sufficient energy to continue driving, potentially requiring additional charging coordinated with shorter breaks. Decisions about when and where to charge consequently affect the timing of subsequent driving periods, breaks, and rests. The extent to which charging can be accommodated without extending route duration depends on both the available infrastructure and how these activities are scheduled.

We study a multi-day electric truck driver scheduling problem with a fixed sequence of customer visits and known charging opportunities. The problem determines when and where to charge, how much energy to replenish, and when to take breaks and daily rests to minimize total route duration subject to HoS and battery constraints.

\subsection{Related literature}

Early studies of the Truck Driver Scheduling Problem (TDSP) examined how to minimize route duration for conventional trucks under HoS regulations \citep{archetti2009trip, goel2010truck}. %
Researchers often formulate the TDSP as a shortest path problem with resource constraints (SPPRC) and solve it using labeling algorithms. These algorithms build feasible schedules by tracking the driving and working time accumulated since the last break or daily rest \citep{drexl2010labelling}. \citet{goel2017exact} develop an exact labeling framework that represents these scheduling decisions without discretizing time, while \citet{tilk2020bidirectional} combine forward and backward labeling to solve the problem more quickly. For BETs, the schedule must also account for the energy needed to reach the next charging opportunity and the time needed to recharge.

These energy considerations have been studied more extensively in the Electric Vehicle Routing Problem (EVRP), where the choice of route depends on where and how much the vehicle can recharge \citep{schneider2014electric, han2025uncertainty, nafstad2025branch}. %
In long-haul freight operations, \citet{zheng2026joint} examine how differences in charging power and electricity prices across stations affect routing and charging decisions. Several routing studies also incorporate driver regulations. In regional distribution, \citet{schiffer2017impact} find that synchronizing charging with mandatory breaks can improve the competitiveness of electric vehicles. \citet{cheng_is_2024} formulate an electric truck routing problem in which charging is coordinated with mandatory breaks and daily rests. Across four US freight corridors, assuming a full recharge at each charging stop, they report journey times 16–32\% longer than for diesel trucks.

Recent studies extend the TDSP to include charging decisions along prescribed single-day routes. \citet{bai2023rollout} use a rollout algorithm to determine where to stop, how long to charge, and when to take breaks, while respecting the daily driving limit and a delivery deadline. \citet{brockmann2025breakandcharge} apply a mixed-integer linear model to data from northwest Germany and find that charging during mandatory breaks can bring electric route durations close to diesel durations under average conditions. \citet{zahringer2024optimizing} use dynamic programming to examine what charging infrastructure is needed to keep the additional time relative to diesel below 30 minutes per day.

\subsection{Research gap and contributions}

Studies of charging and driver scheduling on prescribed routes have focused on single-day operations, where charging can be synchronized with mandatory breaks. On multi-day routes, trucks can also charge during daily rests if charging is available where the driver stops. Charging decisions made on one day therefore affect when the truck needs to stop for charging the next day. It remains unclear under which vehicle and infrastructure conditions electric trucks can complete multi-day routes in times close to those of diesel trucks.

We make three contributions:
(i) we identify conditions that enable efficient multi-day long-haul electric trucking;
(ii) we develop an exact labeling framework to jointly schedule charging, breaks, and daily rests over multiple days; and
(iii) we develop benchmark instances informed by interviews with freight operators, representing different route lengths and customer distributions in long-haul transport.

The remainder of the paper is organized as follows. Section~\ref{sec:problem_definition} defines the scheduling problem, and Section~\ref{sec:spprc} presents the solution framework. Section~\ref{sec:experimental_design} describes the benchmark instances and experimental design. Section~\ref{sec:Computational Results} presents the computational results, and Section~\ref{sec:concluding_remarks} discusses their implications and concludes the paper.


 \section{Problem definition}
    \label{sec:problem_definition}

This paper studies the Electric Vehicle Truck Driver Scheduling Problem (EVTDSP), which concerns the construction of HoS-compliant and energy-feasible schedules for a BET operating on a long-haul route. Given a predefined sequence of customer visits, the objective is to minimize the total route duration by determining the timing of mandatory breaks and daily rests, as well as when, where and how much to  charge the battery. We consider a one-week planning horizon, \(T^{\text{horizon}}=168\) hours, reflecting the regulatory limit on the duration of a weekly work cycle.

The problem is defined on a directed graph \(\mathcal{G}=(\mathcal{N},\mathcal{A})\), where \(\mathcal{N}\) and \(\mathcal{A}\) denote the sets of nodes and arcs, respectively. The node set comprises the customer nodes \(\mathcal{N}^C\), the charging-station nodes \(\mathcal{N}^S\), the origin \(o\), and the destination \(d\), i.e., $\mathcal{N}=\mathcal{N}^C\cup\mathcal{N}^S\cup\{o,d\}$.
Because the sequence of customer visits is predetermined and only charging stations located along this route are considered, all nodes have a unique order. Let \((i_1,\ldots,i_{|\mathcal{N}|})\) denote this order, with \(i_1=o\) and \(i_{|\mathcal{N}|}=d\). The arc set connects consecutive nodes:
$\mathcal{A}=\{(i_k,i_{k+1})\mid k=1,\ldots,|\mathcal{N}|-1\}$.

Each customer node $i\in\mathcal{N}^C$ requires a fixed, non-interruptible service time $s_i$. For each arc $(i,j)\in\mathcal{A}$, the distance $d_{ij}$ and driving time $t_{ij}$ are known. We assume a constant driving speed $v$ and a constant energy-consumption rate $\alpha$ per unit of distance. 
The vehicle has battery capacity $B$, departs from the origin fully charged, and must maintain a nonnegative state of charge throughout the route.

All charging stations are assumed to provide a constant charging power $P^{\mathrm{ch}}$. Charging is therefore linear: adding $q$ units of energy requires $q/P^{\mathrm{ch}}$ units of time. At each station, the truck may continue without charging. If it stops to charge, a partial-charging policy allows charging any amount up to the battery’s remaining capacity, while a full-charging policy requires the truck to leave with a full battery. Multiple charging stops are allowed, but charging cannot be performed during customer service.

The driver’s schedule must satisfy a set of constraints based on the EU HoS rules for driving time, working time, breaks, and daily rests. Two limits apply between consecutive breaks or daily rests: $t_{\texttt{drive}|B}$ bounds driving time, and $t_{\texttt{elapsed}|B}$ bounds elapsed working time. Two additional limits, $t_{\texttt{drive}|R}$ and $t_{\texttt{elapsed}|R}$, bound the corresponding times between consecutive daily rests. We consider standard breaks of at least $t_{\texttt{break}}=45$ minutes and daily rest of at least $t_{\texttt{rest}}=11$ hours. The driver is fully rested at the origin, and split breaks and reduced daily rests are outside the scope of this problem.

Breaks and daily rests may be taken at customer nodes, charging-station nodes, or intermediate points along an arc, but they cannot overlap with customer service. At charging stations, charging may be performed simultaneously with a break or daily rest. Only charging time that extends beyond the break or daily rest adds time to the schedule.

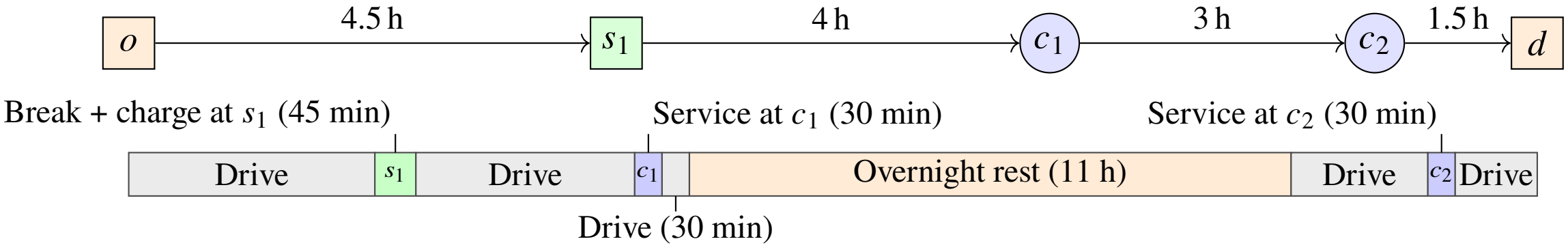
\begin{figure}[htbp!]
\centering
\begin{tikzpicture}[x=.53cm,y=1cm,font=\small,
  stop/.style={draw,fill=white,inner sep=2pt,minimum size=5mm},
  endpoint/.style={stop,fill=orange!15},
  customer/.style={stop,circle,fill=blue!12},
  annotation/.style={font=\footnotesize,inner sep=1pt}]

  \pgfmathsetmacro{\routeScale}{25.75/13}
  \node[endpoint]            (o)  at (0,0)                    {$o$};
  \node[stop,fill=green!15]  (s1) at ({4.5*\routeScale},0)    {$s_1$};
  \node[customer]            (c1) at ({8.5*\routeScale},0)    {$c_1$};
  \node[customer]            (c2) at ({11.5*\routeScale},0)   {$c_2$};
  \node[endpoint]            (d)  at ({13*\routeScale},0)     {$d$};

  \foreach \a/\b/\duration in {o/s1/4.5,s1/c1/4,c1/c2/3,c2/d/1.5}{
    \draw[->] (\a) -- node[above,font=\footnotesize] {\duration\,h} (\b);
  }

  \foreach \start/\finish/\shade in {
      0/4.5/black!8,          
      4.5/5.25/green!22,      
      5.25/9.25/black!8,      
      9.25/9.75/blue!20,      
      9.75/10.25/black!8,     
      10.25/21.25/orange!16,  
      21.25/23.75/black!8,    
      23.75/24.25/blue!20,    
      24.25/25.75/black!8}{   
    \filldraw[fill=\shade,draw=black!70,line width=.4pt]
      (\start,-1.48) rectangle (\finish,-1.06);
  }

  \foreach \pos/\symbol in {4.875/s_1,9.5/c_1,24/c_2}{
    \node[font=\tiny,inner sep=0pt] at (\pos,-1.27) {$\symbol$};
  }
  \foreach \pos in {2.25,7.25,22.5,25}{
    \node[font=\footnotesize] at (\pos,-1.27) {Drive};
  }

  \draw (10,-1.48) -- (10,-1.63);
  \node[annotation,below] at (10,-1.63) {Drive (30 min)};
  \node[font=\footnotesize] at (15.75,-1.27) {Overnight rest (11 h)};

  \foreach \pos/\label/\anchor in {
      4.875/{Break + charge at $s_1$ (45 min)}/south east,
      9.5/{Service at $c_1$ (30 min)}/south west,
      24/{Service at $c_2$ (30 min)}/south east}{
    \draw (\pos,-1.06) -- (\pos,-.88);
    \node[annotation,anchor=\anchor] at (\pos,-.88) {\label};
  }
\end{tikzpicture}
\caption{
An illustrative route for the EVTDSP (top) and the corresponding feasible driver and charging schedule (bottom).  }
\label{fig:route_schedule}
\end{figure}

The EVTDSP therefore determines a sequence of driving, service, charging, break, and rest activities that satisfies all HoS and battery constraints, and minimizes the elapsed time from departure at \(o\) to arrival at \(d\). Figure~\ref{fig:route_schedule} illustrates a prescribed route and a feasible schedule in which charging at \(s_1\) coincides with a mandatory break.

    \section{An exact labeling algorithm}   
    \label{sec:spprc}

We formulate the EVTDSP as a shortest path problem with resource constraints (SPPRC) and solve it by extending the labeling approach of \citet{goel2017exact}. The algorithm chooses charging amounts and the timing of breaks and daily rests along the prescribed route, accounting for charging during these interruptions. Adding battery energy complicates both the resource updates and the exactness argument, so we take a little space to work through the details. For partial charging with daily-rest charging enabled, the resulting algorithm is exact for all instances in this study.

The algorithm tracks \emph{resources}, such as battery energy, total route time, and accumulated driving and elapsed times (since a break or rest). A \emph{label} summarizes the activities chosen so far and the resource values they can produce.

Table~\ref{tab:notation} summarizes the notation. We formulate the SPPRC on the activity network, then develop the resource extension functions and labeling algorithm. Proofs are collected in \ref{app:functional-proofs}.

\begin{table}[htb]
\centering
\caption{Main notation.}

\footnotesize
\label{tab:notation}
\begin{tabular}{@{}ll@{}}

\toprule
\textbf{Symbol} & \textbf{Description} \\
\midrule

\multicolumn{2}{@{}l}{\textit{Networks and sets}} \\[2pt]
$\mathcal{G}=(\mathcal{N},\mathcal{A})$
    & Prescribed route graph, with node set $\mathcal{N}$ and arc set $\mathcal{A}$. \\
$\widetilde{\mathcal{G}}=(\widetilde{\mathcal{N}},\widetilde{\mathcal{A}})$
    & Parameter-free activity network used by the labeling algorithm. \\
$\mathcal{N}^{C},\,\mathcal{N}^{S} \subseteq \mathcal{N}$
    & Sets of customer and charging-station nodes, respectively. \\
$o,d$
    & Origin and destination nodes. \\

\addlinespace
\multicolumn{2}{@{}l}{\textit{Route and vehicle parameters}} \\[2pt]
$d_{ij},\,t_{ij},\,e_{ij}$
    & Distance, driving time, and energy consumption on route arc $(i,j)\in\mathcal{A}$. \\
$s_i$
    & Service time at customer node $i$. \\
$v,\,\alpha$
    & Constant driving speed and energy-consumption rate per unit of distance. \\
$B,\,P^{\mathrm{ch}}$
    & Battery capacity and charging power. \\
$T^{\mathrm{horizon}}$
    & Planning horizon. \\

\addlinespace
\multicolumn{2}{@{}l}{\textit{Hours-of-Service parameters}} \\[2pt]
$t_{\mathrm{break}},\,t_{\mathrm{rest}}$
    & Minimum break and daily-rest durations. \\
$t_{\texttt{drive}|B},\,t_{\texttt{elapsed}|B}$
    & Driving- and elapsed-time limits between consecutive breaks or rests. \\
$t_{\texttt{drive}|R},\,t_{\texttt{elapsed}|R}$
    & Driving- and elapsed-time limits between consecutive daily rests. \\

\addlinespace
\multicolumn{2}{@{}l}{\textit{Labeling notation}} \\[2pt]
$\mathcal L_k$
    & \shortstack[l]{Label at $i_k$: energy interval and resource functions;\\
      remaining driving, available driving $\sigma(S)$, overlap option\\
      and predecessor history.} \\
$T_k^r,\,T_k^r(S)$
    & Value of resource $r$ at $i_k$, for one schedule or as a function of energy. \\
$\mathcal R$ & All seven resources in Table~\ref{tab:resource_windows_partial}.\\
$\RD=\{\ddr,\ddb\}$ & Driving-time resources.\\
$\RE=\{\eer,\eeb\}$ & Elapsed-time resources.\\
$\RH=\RD\cup\RE$ & The four regulatory resources (hours of service).\\
$x,y,q$
    & Arrival energy, departure energy and charged amount $q=y-x$ at a station. \\
$\texttt{SOC}$
    & Battery state of charge. \\
\shortstack[l]{
$f^{\mathrm{start}},f^{\mathrm{drive}},f^{\mathrm{break}},$\\
$f^{\mathrm{rest}},f^{\mathrm{visit}},f^{\mathrm{charge}}$
}
    & \shortstack[l]{Resource extension functions associated with the activity arcs.} \\

$\Sset_k,\loS_k,\hiS_k$ & Energy interval of a label and its lower and upper bounds.\\
$v_k^r,\,S_k^{r,\mathrm{bp}}$ & Lower-end resource value and breakpoint energy.\\
$\beta^r$ & Slope of resource $r$ on an affine arrival-energy interval.\\
$\rho=1/P^{\rm ch}$ & Charging time (h) per unit of energy (kWh).\\
$\delta(S),\Delta,\omega(S)$ & Physical maximum drive, common increment, and residual driving time.\\
$\sigma(S)$ & Uninterrupted driving available for placing an interruption.\\
$h,\tau$ & Eligible overlap duration and additional elapsed charging time.\\
$D_g,V_g$ & Driving and customer service time between consecutive charging stations.\\
\bottomrule
\end{tabular}
\end{table}

\subsection{Parameter-free activity network}\label{sec:ev-network}
The route graph $\mathcal G=(\mathcal N,\mathcal A)$ specifies the order of the stops and the travel time and distance between them. Following \citet{goel2017exact}, we expand it into an activity network that represents the possible sequences of driving, charging, customer service, breaks, and daily rests along the prescribed route. This parameter-free network, denoted by $\widetilde{\mathcal G}=(\widetilde{\mathcal N},\widetilde{\mathcal A})$, is the graph on which we run the labeling algorithm.\footnote{\emph{Parameter-free} means that one arc covers all admissible durations of an activity.} Breaks and daily rests, collectively termed \emph{interruptions}, can take place along a leg or at a station, where they may overlap with charging.

We keep all route nodes and replace each route arc $(i,j)\in\mathcal A$ with an activity subnetwork from $i$ to $j$. Each subnetwork has two intermediate nodes specific to that leg, a \emph{fit} state $\tilde n_{ij}^{\rm fit}$ and a \emph{dull} state $\tilde n_{ij}^{\rm dull}$. The node set of the activity network is therefore
\[
 \widetilde{\mathcal N}=\mathcal N\ \cup\
 \{\tilde n_{ij}^{k}:(i,j)\in\mathcal A,\ k\in\{\mathrm{fit},\mathrm{dull}\}\}.
\]
From a fit state, the driver can drive until a break or daily rest is required or the next route node $j$ is reached, whichever comes first. The driving extension leads to a dull state. If part of the leg remains, an appropriate break or daily rest is needed to return to fit before driving resumes. Once the truck reaches $j$, either state permits a visit to $j$.

\begin{figure}[htbp!]
\centering
\definecolor{fitfill}{HTML}{B9D7DA}
\definecolor{dullfill}{HTML}{E6C8AE}
\definecolor{stationfill}{HTML}{DFE4E7}
\begin{tikzpicture}[scale=0.65, transform shape, ->, thick, auto]

\tikzstyle{main} = [circle, draw=black, minimum size=1.4cm, inner sep=0pt]
\tikzstyle{fit}  = [circle, draw=black, fill=fitfill, minimum size=1.6cm, inner sep=0pt]
\tikzstyle{dull} = [circle, draw=black, fill=dullfill, minimum size=1.6cm, inner sep=0pt]
\tikzstyle{cs}   = [circle, draw=black, fill=stationfill, minimum size=1.4cm, inner sep=0pt]

\node[main] (n) at (0,0) {$n$};
\node[fit]  (fitL) at (4, 3) {$\tilde{n}^{\text{fit}}_{ns}$};
\node[dull] (dullL) at (4, -3) {$\tilde{n}^{\text{dull}}_{ns}$};
\node[cs]   (cs) at (8, 0) {$s$};
\node[fit]  (fitR) at (12, 3) {$\tilde{n}^{\text{fit}}_{sm}$};
\node[dull] (dullR) at (12, -3) {$\tilde{n}^{\text{dull}}_{sm}$};
\node[main] (m) at (16,0) {$m$};

\path (n) edge node[left] {$f^{\text{start}}_{ns}$} (fitL);
\path (n) edge node[left] {$f^{\text{start}}_{ns}$} (dullL);

\path[bend right=28] (fitL) edge node[left] {$f^{\text{drive}}$} (dullL);
\path (dullL) edge node[right, yshift=5pt] {\scriptsize $f^{\text{break}}$} (fitL);
\path[bend right=28] (dullL) edge node[right, yshift=-6pt] {\scriptsize $f^{\text{rest}}$} (fitL);

\path (fitL) edge node[above] {$f^{\text{visit}}_{ns}$} (cs);
\path (dullL) edge node[below] {$f^{\text{visit}}_{ns}$} (cs);

\path (cs) edge node[above] {$f^{\text{start}}_{sm}\!\circ f^{\text{charge}}$} (fitR);

\path[bend right=28] (fitR) edge node[left] {$f^{\text{drive}}$} (dullR);
\path (dullR) edge node[right, yshift=5pt] {\scriptsize $f^{\text{break}}$} (fitR);
\path[bend right=28] (dullR) edge node[right, yshift=-6pt] {\scriptsize $f^{\text{rest}}$} (fitR);

\path (fitR) edge node[above right] {$f^{\text{visit}}_{sm}$}  (m);
\path (dullR) edge node[below right] {$f^{\text{visit}}_{sm}$} (m);
\end{tikzpicture}
\caption{Parameter-free activity subnetworks for two consecutive customer
nodes, \(n\) and \(m\), with an intermediate charging-station
node \(s\). Each activity arc in \(\widetilde{\mathcal A}\) is associated with
the indicated resource extension function.}
\label{fig:subnetwork_cs_partial}
\end{figure}
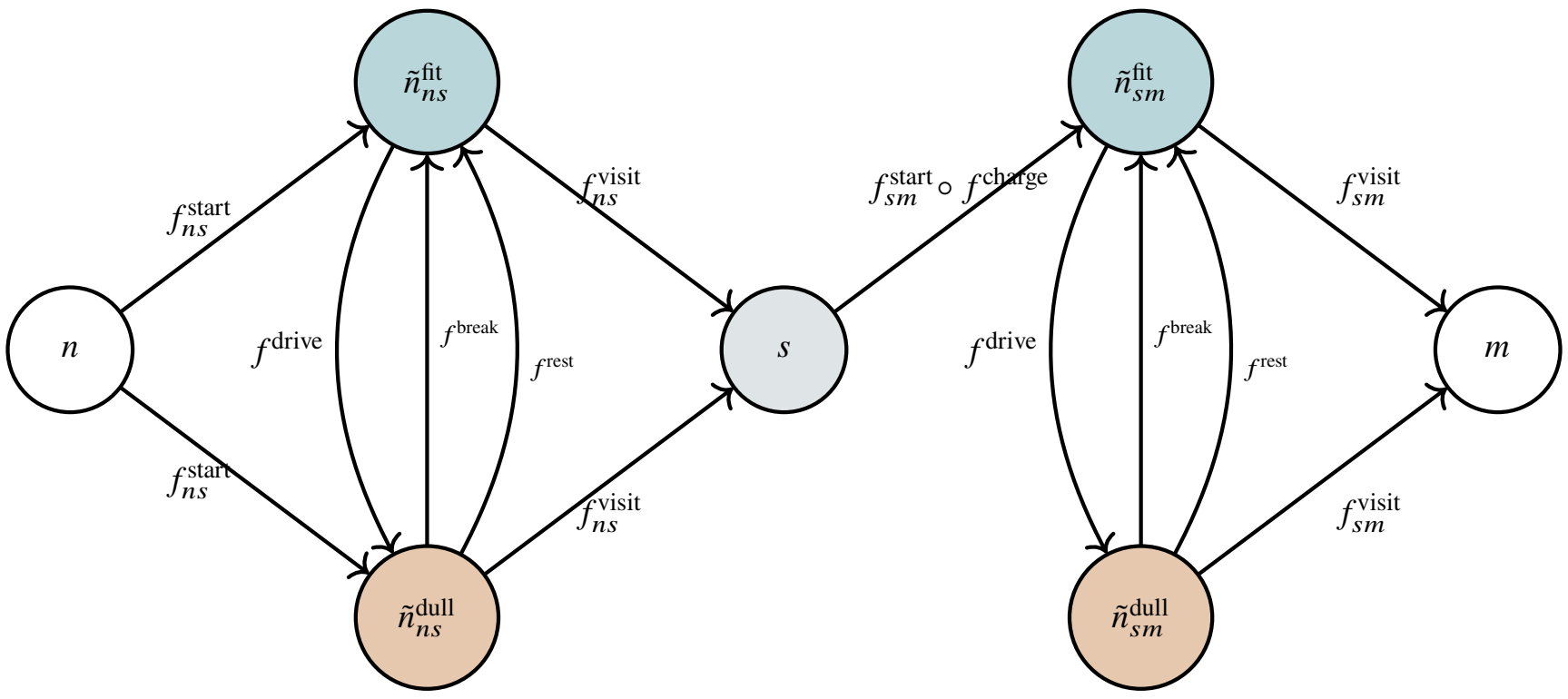

The arc set $\widetilde{\mathcal A}$ connects the route and intermediate nodes. Each arc represents a driver or vehicle activity and has a \emph{resource extension function} (REF) that updates the resources of the label. Figure~\ref{fig:subnetwork_cs_partial} shows how to read these arcs on two consecutive legs, $(n,s)$ and $(s,m)$, with a charging station $s$ between customers $n$ and $m$.

A \emph{start arc} initializes a leg by setting the driving time remaining and reserving the energy needed to reach its endpoint. From a customer it can lead to either intermediate state, allowing a break before departure. A \emph{driving arc} advances the truck along the leg and leads from fit to dull. A \emph{break arc} and a \emph{daily-rest arc} each lead back to fit. They record the duration of the interruption and reset the corresponding accumulated driving and elapsed times. A \emph{visit arc} completes the leg and adds any service required at the node reached.

At $s$, a \emph{charging arc} represents the choice of how much energy to charge before starting the next leg. Charging zero energy represents passing the station. The outgoing arc in Figure~\ref{fig:subnetwork_cs_partial} applies $f^{\rm charge}$ followed by $f^{\rm start}_{sm}$ and leads to the fit state on $(s,m)$. To represent charging during an interruption at $s$, we place the interruption at the end of $(n,s)$, immediately before the visit to $s$. The charging REF then accounts for the overlap.

\subsection{A resource-constrained shortest path formulation}\label{sec:ev-physical}
We now specify which paths through the activity network represent feasible EVTDSP schedules and how to obtain their route durations. Table~\ref{tab:resource_windows_partial} lists the resources and their allowed ranges. Driving speed, energy consumption and charging power are constant. Customer service has no time windows, and stations require no separate service time.

\begin{table}[!htbp]
\centering
\caption{Resources $r\in\mathcal R$ and their feasibility windows.}
\label{tab:resource_windows_partial}
\small
\begin{tabular}{@{}lll@{}}
\toprule
\textbf{Resource} & \textbf{Description} & \textbf{Feasibility window} \\
\midrule
$\texttt{time}$ & Total time elapsed since departure & $[0,T^{\text{horizon}}]$ \\
$\texttt{timeToNext}$ & Remaining driving time on current route arc & $[0,t_{ij}]$ \\
$\texttt{drive|R}$ & Driving time since last daily rest & $[0,t_{\texttt{drive}|R}]$ \\
$\texttt{drive|B}$ & Driving time since last break or rest & $[0,t_{\texttt{drive}|B}]$ \\
$\texttt{elapsed|R}$ & Elapsed time since last daily rest & $[0,t_{\texttt{elapsed}|R}]$ \\
$\texttt{elapsed|B}$ & Elapsed time since last break or rest & $[0,t_{\texttt{elapsed}|B}]$ \\
$\texttt{SOC}$ & Available battery energy
  & $[0,\,B]$ \\
\bottomrule
\end{tabular}
\end{table}

The regulatory limits used here are $t_{\ddb}=4.5$, $t_{\eeb}=6$, $t_{\ddr}=9$ and $t_{\eer}=13$ hours. The minimum break and daily-rest durations are $\tbr=0.75$ and $\tre=11$ hours, respectively, and the planning horizon is $T^{\mathrm{horizon}}=168$ hours.

Let $P$ be an $o$--$d$ path with successive nodes $i_1=o,\ldots,i_n=d$, and let $a_k$ denote the activity arc from $i_k$ to $i_{k+1}$. At the $k$th node, the resource vector $\mathbf T_k=(T_k^r)_{r\in\mathcal R}$ records all resource values for the same schedule. At the origin, route time and the four regulatory resources start at zero, the battery is full, and no leg has been started.

The path fixes the activity order but leaves durations and charging amounts to be chosen. Let $u_k$ denote the decision for activity $a_k$, such as its driving duration or charging amount. The set $\mathcal T(P)$ contains the resource vectors attainable at the destination by feasible schedules following $P$. A vector $\mathbf T_n$ belongs to this set if admissible decisions $u_1,\ldots,u_{n-1}$ and resource vectors starting at the origin satisfy
\begin{align}
 a^r_{i_k}\le T^r_k\le b^r_{i_k}
 &\qquad r\in\mathcal R,\ k=1,\ldots,n,\label{eq:ev-window}\\
 \mathbf T_{k+1}=f_{a_k}(\mathbf T_k,u_k)
 &\qquad k=1,\ldots,n-1.\label{eq:ev-extension}
\end{align}
The first condition requires each resource to lie in its window $[a_{i_k}^r,b_{i_k}^r]$ at node $i_k$. The second applies the REF of the chosen arc to all resources using the same decision $u_k$. A path is feasible if $\mathcal T(P)$ is nonempty.

Now let $\mathcal P$ denote the set of all origin--destination paths in the activity network. Minimizing arrival time over the feasible paths and the schedules they admit gives the objective
\[
  \min_{P\in\mathcal P:\,\mathcal T(P)\ne\varnothing}
                      \ \min_{\mathbf T_n\in\mathcal T(P)}T_n^{\rm time}.
\]
Writing $\RD$ and $\RE$ for the driving- and elapsed-time resources, the four regulatory resources are $\RH=\RD\cup\RE$, and the complete set is
\[
  \mathcal R=\RH\cup\{\mathrm{time},\tnext,\soc\}.
\]

\paragraph{Resource extensions for a single schedule}
At the start of leg $(i,j)$, we reserve the energy $e_{ij}=\alpha d_{ij}=\alpha vt_{ij}$ needed to reach $j$. During the leg, $T^{\soc}$ therefore denotes the energy that will remain on arrival. The truck's physical battery level also includes the reserved energy for the unfinished part of the leg.

For a single schedule with current resource vector $\mathbf T$, the longest uninterrupted drive allowed by the remaining leg length and the driver limits is
\begin{equation}
 \delta(\mathbf T)=\min\bigl\{T^{\tnext},\ \min_{r\in\RH}(t_r-T^r)\bigr\}. \label{eq:delta1}
\end{equation}
Table~\ref{tab:ref_temporal_hos} gives the resource updates for starting a leg, driving, taking a break or daily rest, and visiting a node. A chosen driving duration $0\le u\le\delta(\mathbf T)$ adds $u$ to route time and all four regulatory resources.

A visit is possible only when $T^{\tnext}=0$. Customer service counts towards route time and both elapsed-time resources.
\begin{table}[htbp]\centering\small
\caption{Resource extension functions on leg $(i,j)$. Each entry gives the outgoing value of resource $r$. A dash retains its incoming value $T^r$.}\label{tab:ref_temporal_hos}
\begin{tabular}{@{}lccccc@{}}\toprule
$r$ & $f^{\rm start}_{ij}$ & $f^{\rm drive}_{u}$ & $f^{\rm break}$ & $f^{\rm rest}$ & $f^{\rm visit}_{ij}$\\\midrule
$\mathrm{time}$ & --- & $T^r+u$ & $T^r+\tbr$ & $T^r+\tre$ & $T^r+s_j$\\
$\tnext$ & $t_{ij}$ & $T^r-u$ & --- & --- & ---\\
$\ddr$ & --- & $T^r+u$ & --- & $0$ & ---\\
$\ddb$ & --- & $T^r+u$ & $0$ & $0$ & ---\\
$\eer$ & --- & $T^r+u$ & $T^r+\tbr$ & $0$ & $T^r+s_j$\\
$\eeb$ & --- & $T^r+u$ & $0$ & $0$ & $T^r+s_j$\\
$\soc$ & $T^r-e_{ij}$ & --- & --- & --- & ---\\\bottomrule
\end{tabular}\end{table}

\paragraph{Charging extension}
The charging extension updates battery energy and route time, accounting for charging during a break or daily rest.
Let $x$ and $y$ denote arrival and departure energy at the same charging station, before reserving energy for the next leg. The driver chooses the charged amount $q=y-x$, with $0\le q\le B-x$. Charging takes $\rho q$ hours, where $\rho=1/P^{\rm ch}$.

The activity network records an interruption before charging, so its minimum duration is already included in route time. For an interruption immediately preceding charging at the station, the available overlap is $h=\tbr$ for a break and $h=\tre$ for a daily rest; otherwise $h=0$. The label's history tracks this option, which is cleared after charging or any positive driving or service. The additional route time is
\begin{equation}
 \tau(x,y)=\max\{0,\rho(y-x)-h\}. \label{eq:ev-tau}
\end{equation}
Charging beyond the minimum interruption duration extends that break or daily rest; the resources reset by the interruption remain zero at departure.
Table~\ref{tab:ref_charging} gives the corresponding updates for $f^{\rm charge}$. The outgoing arc then applies $f^{\rm start}_{ij}$ to reserve energy for the next leg.
\begin{table}[htbp]\centering\small
\caption{Charging resource extension function ($f^{\rm charge}$). Driving resources and remaining driving are unchanged.}\label{tab:ref_charging}
\begin{tabular}{@{}lccc@{}}\toprule
Resource & Without overlap & With break & With daily rest\\\midrule
$\mathrm{time}$ & $T^{\rm time}+\tau$ & $T^{\rm time}+\tau$ & $T^{\rm time}+\tau$\\
$\eer$ & $T^{\eer}+\tau$ & $T^{\eer}+\tau$ & $0$\\
$\eeb$ & $T^{\eeb}+\tau$ & $0$ & $0$\\
$\soc$ & $y$ & $y$ & $y$\\\bottomrule
\end{tabular}\end{table}

\subsection{Functional resource extension functions}\label{sec:ev-functional}

The REFs in Section~\ref{sec:ev-physical} update a single schedule for a given decision. Continuous charging gives intervals of battery levels and corresponding resource values. We represent these choices by resource functions over energy intervals and update them using \emph{functional REFs}.

Each label represents one energy interval and describes route time and the four regulatory resources as functions of battery energy. With constant charging power, these functions are piecewise linear, with breakpoints arising from synchronization and resource resets. When an extension splits an energy interval, each surviving part is represented by a separate label.

Consider a label at activity node $i_k$, with energy interval $\Sset_k=[\loS_k,\hiS_k]$. For each $S\in\Sset_k$, the resource functions give the corresponding route time and regulatory resource values, written $\mathbf T_k(S)=(T_k^r(S))_{r\in\RH\cup\{\mathrm{time}\}}$. The SOC resource is $S$ itself, and the remaining driving time $T_k^{\tnext}$ is common to the interval.

\subsubsection{A common driving increment}

Schedules represented by the same label follow the same sequence of activities, but their charging amounts and the locations of breaks or daily rests can differ. They may therefore allow different driving distances before the next required interruption. We advance them to a common road position while allowing the interruption location to depend on battery energy.

In \eqref{eq:delta1}, $\delta(\mathbf T)$ was defined as the maximum uninterrupted driving time from a physically feasible resource vector $\mathbf T$. We write $\delta(S)=\delta(\mathbf T_k(S))$ for the schedule associated with battery level $S$. We now define the common increment $\Delta$ as the longest uninterrupted driving time available among the schedules represented by the label. It sets the common road position to which we advance them, even if some schedules require an interruption before reaching it. The regulatory resource functions are nondecreasing in battery energy, so $\delta(S)$ is nonincreasing and attains its maximum at $\loS_k$. Thus
\begin{equation}
 \begin{aligned}
 \Delta&=\max\left\{0,\max_{S\in\Sset_k}\delta(S)\right\}
         =\max\{0,\delta(\loS_k)\}\\
       &=\max\left\{0,\min\left\{T_k^{\tnext},
              \min_{r\in\RH}\left(t_r-T_k^r(\loS_k)\right)
              \right\}\right\}.
 \end{aligned}
 \label{eq:delta_functional}
\end{equation}
$\Delta$ is set anew for each label and is fixed across its battery interval. Every schedule is advanced by $\Delta$ driving hours. For a feasible incoming schedule, the remaining $\Delta-\delta(S)$ hours must come after an interruption. We call this amount the \emph{residual driving}, denoted by $\omega(S)$. At the common position, let $\widetilde T^r(S)=T_k^r(S)+\Delta$ for $r\in\RH\cup\{\mathrm{time}\}$. The residual driving equals the largest excess over the regulatory limits:
\begin{equation}
 \omega(S)=\max\{0,\max_{r\in\RH}(\widetilde T^r(S)-t_r)\}.
 \label{eq:omega}
\end{equation}
This expression also applies when the incoming resource values are provisional.
For example, suppose the common increment is 40 minutes, while one driver can drive only 35. A break for this driver is taken after 35 minutes, followed by five minutes of driving. Both schedules reach the same road position. The latter driver has accumulated five minutes of both driving and elapsed time since the break.

A \emph{modified interruption extension} places the break or daily rest before the residual driving. Starting from the resource values at the common position, it removes the residual driving, applies the interruption, and adds the residual driving again. For $a\in\{\mathrm{break},\mathrm{rest}\}$, this gives
\[
 \hat f^a=f^{\rm drive}_{\omega(S)}\circ f^a\circ f^{\rm drive}_{-\omega(S)}.
\]
The negative driving increment reverses the resource update for $\omega(S)$ hours of driving.

Let $\sigma(S)$ denote the uninterrupted driving available for placing the interruption, starting from a feasible point in the schedule. We require $\omega(S)\le\sigma(S)$ so that the move does not cross an earlier service, charging activity or interruption. Unlike $\Delta$, this available driving can include earlier extensions: if a modified break leaves 5 minutes of residual driving and the next drive adds 40 minutes, then $\sigma(S)=45$ minutes.

At the interruption's actual location, all regulatory resources must be feasible; a break must also fit within the daily elapsed-time limit. After the modified extension, $\sigma(S)=\omega(S)$. Resource values at the common position may still be provisional, requiring another interruption before a route-node visit. After positive service or a charging extension, including a zero charge, we set $\sigma=0$ and clear the preceding overlap option.

Table~\ref{tab:mf-modified} gives the resource values at the common position.
\begingroup
\setlength{\intextsep}{6pt}
\begin{table}[H]\centering\small
\setlength{\abovecaptionskip}{0pt}
\caption{Modified interruption at a common road position. The incoming resource values $\widetilde T$ already include the common drive. Battery energy and remaining driving time stay fixed.}\label{tab:mf-modified}
\begin{tabular}{@{}lcc@{}}\toprule
Resource & Modified break & Modified daily rest\\\midrule
$\mathrm{time}$ & $\widetilde T^{\rm time}+\tbr$ & $\widetilde T^{\rm time}+\tre$\\
$\ddr$ & $\widetilde T^{\ddr}$ & $\omega(S)$\\
$\ddb$ & $\omega(S)$ & $\omega(S)$\\
$\eer$ & $\widetilde T^{\eer}+\tbr$ & $\omega(S)$\\
$\eeb$ & $\omega(S)$ & $\omega(S)$\\\bottomrule
\end{tabular}
\end{table}
\endgroup
Moreover, the following proposition shows that the common-position update gives the same resource values as placing the interruption at its actual location.
\begin{proposition}[Common driving increment and residual driving]\label{prop:virtual_driving}
For a label whose represented schedules are feasible, $\Delta\ge\delta(S)$ and $\omega(S)=\Delta-\delta(S)$ for every $S\in\Sset_k$. For either interruption $a\in\{\mathrm{break},\mathrm{rest}\}$, the modified interruption extension at the common position gives the same resource values as driving $\delta(S)$, taking $a$, and driving $\omega(S)$.
\end{proposition}

\subsubsection{Representation of the resource functions}

For a fixed arrival state at a station, charging adds no route time while it fits within an overlapping break or daily rest. Beyond that overlap, each additional unit of energy requires $\rho$ hours. Thus, we represent route time and the four regulatory resources by functions that are constant, increase at slope $\rho$, or remain constant up to a breakpoint and then increase:
\begin{equation}
 T_k^r(S)=\max\{a_r,b_r+\rho S\},\qquad r\in\RH\cup\{\mathrm{time}\},
 \label{eq:functional_representation}
\end{equation}
where $a_r$ is a constant value and $b_r$ is the intercept of the increasing line.

The intersection of the two expressions is the breakpoint of the piecewise linear function. If one expression is higher throughout the energy interval, the function is constant or linear throughout.

The charging extension in Section~\ref{sec:charging-selection} produces functions of this form. The following proposition shows that non-charging extensions---starting a leg, driving, route-node visits (including customer service), and modified interruptions---preserve it as well. They can change the coefficients and move the breakpoint, but each resource function still has at most one breakpoint on each surviving interval.
\begin{proposition}[Representation of the resource functions]\label{prop:functional_structure}
If the resource functions of an incoming label have the form in \eqref{eq:functional_representation}, every sequence of non-charging extensions preserves this form on each surviving energy interval.
\end{proposition}

\begin{figure}[H]
\centering
\begin{tikzpicture}[x=1cm,y=0.85cm,>=Stealth,font=\small]

\draw[->] (0,0) -- (8.6,0);
\draw[->] (0,0) -- (0,4.5);
\node[anchor=north] at (4.3,-0.9) {Battery energy $S$};
\node[rotate=90] at (-1.0,2.25) {Resource value $T_k^r(S)$};
\draw[gray!65,densely dotted] (1,0) -- (1,2);
\draw[gray!65,densely dotted] (3.7,0) -- (3.7,2);
\draw[gray!65,densely dotted] (7.7,0) -- (7.7,3.8);
\draw[gray!65,densely dotted] (0,2) -- (1,2);
\foreach \x/\lab in {1/\loS_k,3.7/S_k^{r,\mathrm{bp}},7.7/\hiS_k}{
  \draw (\x,0.07) -- (\x,-0.07);
  \node[below=4pt] at (\x,0) {$\lab$};
}
\draw (-0.07,2) -- (0.07,2);
\node[left=4pt] at (0,2) {$v_k^r$};

\draw[gray!75,dashed] (1,0.785) -- (7.7,3.8);
\draw[gray!75,dashed] (1,2) -- (7.7,2);
\node[right] at (7.7,2) {$a_r$};
\node[right] at (7.7,3.8) {$b_r+\rho S$};
\draw[very thick] (1,2) -- (3.7,2) -- (7.7,3.8);
\fill (1,2) circle (1.5pt);
\fill (3.7,2) circle (2pt);
\fill (7.7,3.8) circle (1.5pt);
\node[above] at (5.8,3.18) {slope $\rho$};
\end{tikzpicture}
\caption{Resource function over a label's energy interval.}
\label{fig:resource-function}
\end{figure}
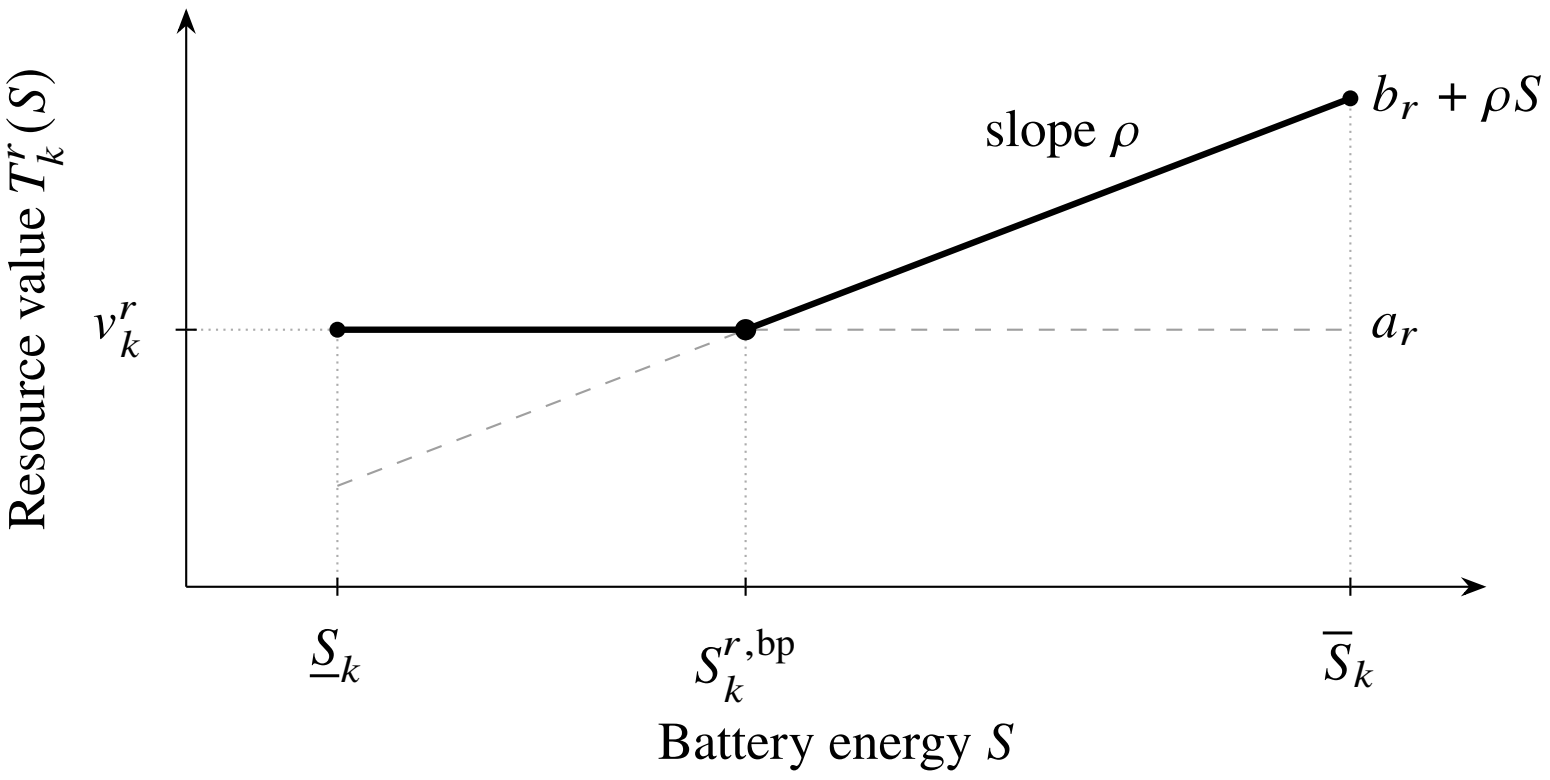

Given the energy interval and charging slope $\rho$, each resource function is fully determined by its value $v_k^r$ at the lower energy bound $\loS_k$ and the breakpoint energy $S_k^{r,\mathrm{bp}}$ at which it starts to rise. This gives
\begin{equation}
 T_k^r(S)=v_k^r+\rho\max\{0,S-S_k^{r,\mathrm{bp}}\},\qquad
 \loS_k\le S_k^{r,\mathrm{bp}}\le\hiS_k.
 \label{eq:mf-knot}
\end{equation}
Setting $S_k^{r,\mathrm{bp}}=\hiS_k$ represents a constant function over the interval; setting $S_k^{r,\mathrm{bp}}=\loS_k$ represents a function that rises throughout.
Figure~\ref{fig:resource-function} illustrates a function with a breakpoint inside the energy interval.

The minimum of each regulatory resource is its lower-end value $v_k^r$, so computing $\Delta$ requires only the resource vector at $\loS_k$.

\subsubsection{Resource functions on arrival at a charging station}

To develop the charging extension, we first establish properties of the slopes and breakpoints of the incoming resource functions, expressed in arrival energy $x$.

On an energy subinterval containing no resource breakpoint, each function in \eqref{eq:functional_representation} reduces to a single linear expression,
\[
 T_k^r(x)=c_r+\beta^r x,\qquad r\in\RH\cup\{\mathrm{time}\}.
\]
For its constant segment, $c_r=a_r$ and $\beta^r=0$; for its increasing segment, $c_r=b_r$ and $\beta^r=\rho$. Thus, $\beta^r$ can only be zero or $\rho$: the resource value either stays constant or increases by $\rho$ hours per additional unit of arrival energy. The following properties describe these breakpoints and slopes.

\begin{proposition}[Bound on number of regulatory breakpoints]\label{prop:charging_segments}
Suppose the regulatory resource functions are affine over a label's energy interval immediately after charging at the previous station. On arrival at the next charging station, the four regulatory resource functions have at most two distinct interior breakpoints on each surviving energy interval.
\end{proposition}

The bound reflects the two resource pairs reset by breaks and daily rests. It gives at most three subintervals with constant regulatory slopes; route time, $\sigma(S)$ and charging overlap may require additional splits. Proposition~\ref{prop:breakpoint_preservation} in the appendix describes when a common breakpoint is preserved.

\begin{proposition}[Ordering of regulatory slopes]\label{prop:slope_invariant}
Suppose that immediately after charging at the previous station the regulatory resources are affine, the driving resources are constant, and $\beta^{\eeb}\le\beta^{\eer}$. On every affine interval of the non-charging extensions up to the next station,
\[
 \beta^{\eer}\ge\beta^r\quad r\in\RH,\qquad
 \beta^{\ddb}\le\beta^{\eeb}.
\]
\end{proposition}

These inequalities restrict which slope combinations need to be considered when selecting arrival energy.

\subsubsection{Selecting arrival energy for a given departure energy}\label{sec:charging-selection}

Different arrival energies $x$ can lead to the same departure energy $y$ by charging different amounts. We determine when one arrival choice minimizes route time and all regulatory resource values after charging.

The arrival-energy intervals used for charging must have constant slopes for route time, the regulatory resources, and $\sigma(S)$, and a fixed charging overlap. We split the label's arrival-energy interval at these breakpoints and wherever the available charging overlap changes. Each closed interval uses an overlap option feasible at both endpoints; a better overlap available only at a boundary energy is retained separately. A break or daily rest can overlap charging only if it occurs at the station, with no intervening driving or service.

A singleton arrival interval has no energy choice to make. Otherwise, consider one resulting interval $I=[L,U]$, with fixed overlap duration $h$. For each $x\in I$, the greatest departure energy available without extra time is $\min\{B,x+h/\rho\}$. Charging to this level within the overlap leaves route time and all regulatory resources unchanged, so lower departure energy levels offer no advantage. Thus, for arrival energy $x$, we need only consider departure energy levels satisfying
\begin{equation}
             \min\{B,x+h/\rho\}\le y\le B .
 \label{eq:mf-out}
\end{equation}
For fixed $y<B$, feasible arrival energy levels before applying the resource windows lie in $[L,\min\{U,y-h/\rho\}]$, if nonempty. Along that interval the additional charge time is $\rho(y-x)-h$. Arriving with one extra kWh saves $\rho$ hours of charging at this station. Consequently, the outgoing driving resources have slopes $\beta^d$ in $x$, while each elapsed-time resource not reset by the interruption has slope $\beta^e-\rho$. If the incoming route time has slope $\rho$, the saving exactly offsets the extra incoming time, and departure time is the same for all such $x$.

Let $\mathcal R_{E}^{\rm nr}$ contain the elapsed-time resources not reset by the break or daily rest associated with charging. If charging overlaps neither, both elapsed-time resources belong to this set. With incoming route-time slope $\rho$, a sufficient condition for selecting one arrival energy that minimizes route time and all regulatory resource values after charging to a given departure energy is
\begin{equation}
                  \beta^d\le\beta^e
       \qquad d\in\RD,\ e\in\mathcal R_{E}^{\rm nr}.
 \label{eq:mf-compat}
\end{equation}
This condition compares driving-resource slopes with those of elapsed-time resources not reset by the interruption. Proposition~\ref{prop:slope_invariant} guarantees it for elapsed time since the last daily rest. Only elapsed time since the last break or rest can violate the condition, when it is not reset by the charging interruption.

\begin{proposition}[Selection of the incoming SOC]\label{prop:affine_charging}
Consider an arrival-energy interval $I=[L,U]$ on which all incoming resource functions are affine and the same charging overlap option applies, with duration $h$. Both $L$ and $U$ must correspond to arrival schedules with this overlap option. Suppose that route time has slope $\rho$ and the regulatory slopes belong to $\{0,\rho\}$ and satisfy \eqref{eq:mf-compat}. For each attainable departure energy $y<B$, an arrival energy that simultaneously minimizes route time and all regulatory resource values after charging is
\begin{equation}
 x^*(y)=
 \begin{cases}
     L, & \text{if a driving resource increases with arrival energy},\\
     \min\{U,y-h/\rho\}, & \text{if both driving resources are constant}.
 \end{cases}
 \label{eq:mf-choice}
\end{equation}
For a full-battery departure, $y=B$, use $L$ in the first case. In the second case, use
$x^*(B)=\max\{L,\min\{U,B-h/\rho\}\}$.
\end{proposition}

For $y<B$, the two cases have a simple interpretation. If a driving resource increases with arrival energy, choosing the lowest arrival energy $L$ leaves the most driving time available. Condition~\eqref{eq:mf-compat} ensures that the extra charging exactly offsets the lower incoming elapsed-time values for resources not reset by the interruption. Route time is also unchanged, so the lower arrival energy is no worse for any resource.

If both driving resources are constant, a higher arrival energy requires less charging without increasing accumulated driving. The outgoing elapsed-time values can only decrease or stay constant, and route time stays the same. We therefore choose the highest arrival energy allowed by $I$ and \eqref{eq:mf-out}, namely $\min\{U,y-h/\rho\}$.

For a full battery in the second case, arrival energy $B-h/\rho$ is enough to complete charging within the overlap. A higher arrival energy means arriving later without reducing the time added by charging, which is already zero. We therefore choose this threshold, or the nearest endpoint of $[L,U]$ if it lies outside the interval.

Substituting $x^*(y)$ into the charging REF gives each outgoing resource as a function of departure energy $y$. On each resulting energy interval of positive length, the driving resources are constant, route time has slope $\rho$, and the elapsed-time resources are affine with slopes zero or $\rho$. These choices are compared with candidates from the other incoming intervals and labels at the same station. We apply this charging extension at every station, including when no energy is charged.

\subsubsection{Completeness of the charging selection}\label{sec:charging-completeness}

We now show that it suffices to extend arrival intervals satisfying \eqref{eq:mf-compat}. Under the route condition below, every feasible charging departure from another interval has an equal or better alternative represented through the ordinary extensions.

For the charging decision at the current station, let $g$ denote the section of the prescribed route from the immediately preceding charging station to the current one, including any customer visits between them. The preceding station counts even if the truck charged no energy there. Let $D_g$ and $V_g$ be the total driving and customer service time in this section. We require the following sufficient condition for every such section along the route:
\begin{equation}
 D_g\le t_{\ddb},\qquad
 D_g+V_g\le t_{\eeb}
 \qquad\text{for every route section }g.
 \label{eq:station-gap}
\end{equation}
The bounds compare total driving and service in $g$ with the two break-related limits. With the parameter values in Section~\ref{sec:ev-physical}, they become $D_g\le4.5$ and $D_g+V_g\le6$ hours.

\begin{proposition}[Sufficiency of the charging selection]\label{prop:charging-coverage}
Suppose \eqref{eq:station-gap} holds. For every feasible charging departure from an arrival interval violating \eqref{eq:mf-compat}, the ordinary extensions and dominance test preserve an alternative with no larger route time or regulatory resources and at least as much energy. The algorithm can therefore discard arrival intervals violating \eqref{eq:mf-compat}.
\end{proposition}

By Proposition~\ref{prop:slope_invariant}, an interval violating \eqref{eq:mf-compat} has $\beta^{\ddr}=\rho$, $\beta^{\eeb}=0$ and no charging overlap. The daily-driving function is constant when leaving the previous station, and only a modified daily rest can give it slope $\rho$. That rest assigns the same function to all four regulatory resources, so their different arrival slopes require a subsequent break.

Condition~\eqref{eq:station-gap} allows the driver to continue from the last daily rest to the current station without another interruption. The ordinary driving, visit and start arcs represent this continuation, followed by a break at the station. It uses one break in place of one or more earlier breaks, with no greater route time or regulatory resource values and with charging overlap available. The appendix shows that common driving and dominance preserve these alternatives over the entire arrival-energy interval.

\subsection{Labeling algorithm}\label{sec:mf-alg}

The labeling algorithm seeks a minimum-duration schedule by extending labels along the arcs of the activity network, using the functional REFs defined above. We now describe the feasibility and dominance checks applied after each extension and the rule for choosing the next label to extend. Algorithm~\ref{alg:functional-labeling} gives the full pseudocode.

\paragraph{Feasibility}
Battery bounds and the route horizon apply to every label. All regulatory limits must hold at route-node visits, after any service, and after charging. At intermediate common positions, regulatory values may be provisional; the modified-interruption tests instead enforce feasibility at each interruption's actual location.

For any applicable resource limit $T_k^r(S)\le t_r$, the smallest value is $v_k^r$. If $v_k^r>t_r$, we discard the label. Otherwise, \eqref{eq:mf-knot} gives the bound $S\le S_k^{r,\mathrm{bp}}+(t_r-v_k^r)/\rho$. We shorten the energy interval accordingly and discard it if empty. Completed schedules are reconstructed and checked before acceptance.

\paragraph{Dominance}
A label dominates another if it can match every feasible continuation of the other label without increasing route time. The dominated label can then be discarded.
We use the following sufficient test to determine whether label $A$ dominates label $C$. The labels must be at the same activity node and remaining distance, with matching charging overlap options. We require $\hiS_A\ge\hiS_C$. For each energy $s\in\Sset_C$, we compare its schedule with the schedule in $A$ at energy $\hat s=\max\{s,\loS_A\}$. This uses the same energy if available in $A$, or its lower energy bound otherwise. We require
\begin{equation}
       T_A^r(\hat s)\le T_C^r(s)\quad r\in\RH\cup\{\mathrm{time}\},\qquad
       \sigma_A(\hat s)\ge\sigma_C(s).
 \label{eq:ev-dom}
\end{equation}
For every schedule in $C$, the selected schedule in $A$ therefore offers at least as much energy, no greater route time or regulatory resource values, and at least as much consecutive driving in which to place an interruption. Any charging overlap available to the schedule in $C$ must also be available to the selected schedule in $A$.

To check the inequalities over the whole energy interval, we split it at the breakpoints of the compared resource functions and of $\sigma_A$ and $\sigma_C$, and at $s=\loS_A$, where the expression for $\hat s$ changes. On each resulting subinterval, the differences in \eqref{eq:ev-dom} are affine, so checking its two endpoints is sufficient. Checking only the endpoints of the original interval could miss a violation inside it.

\paragraph{Search procedure}
The search maintains a set of labels awaiting extension and selects the one with the smallest lower bound on route duration: its earliest represented time plus the remaining driving and service time. This is a lower bound because those remaining activities are unavoidable.

\begin{algorithm}[H]
\caption{Functional labeling algorithm}\label{alg:functional-labeling}
\small
\begin{algorithmic}[1]
\Require A route satisfying \eqref{eq:station-gap}; partial charging and daily-rest charging enabled.
\State Initialize the set of labels awaiting extension with the origin label: energy $B$, route time and regulatory resources zero, $\sigma=0$, and no available overlap.
\While{a label awaits extension}
  \State Select and remove the label with the smallest lower bound on route duration.
  \If{the destination is reached}
    \State Reconstruct, check and return the earliest represented schedule.
  \ElsIf{the current node is a station}
    \State Split its arrival-energy interval into affine subintervals with a fixed overlap option; retain boundary energies separately when needed.
    \For{each subinterval satisfying \eqref{eq:mf-compat}}
      \State Apply the charging REF, using the sole arrival energy for a singleton interval and Proposition~\ref{prop:affine_charging} otherwise.
      \State Apply the next leg's start REF.
    \EndFor
  \ElsIf{the current node is the origin or a customer}
    \State Generate the admissible start extensions.
  \Else
    \If{the leg is complete}
      \State Generate the visit extension.
    \EndIf
    \If{the current node is fit}
      \State Generate the common driving extension, including a zero drive when $\Delta=0$.
    \Else
      \State Generate both modified interruption extensions: break and daily rest.
    \EndIf
  \EndIf
  \State Apply the feasibility and interruption-placement tests, remove dominated labels, and retain surviving successors for extension.
\EndWhile
\State Report infeasibility.
\end{algorithmic}
\end{algorithm}

Each label records its predecessor. Reconstructing the final path recovers charging amounts and the physical interruption locations.

\begin{theorem}[Conditional exactness]\label{thm:functional-exact}
For the model in Section~\ref{sec:ev-physical}, with partial charging and daily-rest charging enabled, suppose \eqref{eq:station-gap} holds. In exact arithmetic, Algorithm~\ref{alg:functional-labeling} terminates and returns a minimum-duration feasible schedule, or reports infeasibility.
\end{theorem}

For the station placement used in our experiments, a sufficient parameter check is
\begin{equation}
 \frac{2d_{\rm CS}}{v}\le t_{\ddb},\qquad
 \frac{2d_{\rm CS}}{v}+s_{\max}\le t_{\eeb},
 \label{eq:station-gap-parameters}
\end{equation}
where $d_{\rm CS}$ is station spacing and $s_{\max}$ is the largest customer service time. In the partial-charging experiments with daily-rest charging enabled, $d_{\rm CS}\le100$~km, $v=60$~km/h and $s_{\max}=0.4938$~h. The two left-hand sides are at most $3.3334<4.5$ and $3.8272<6$~h, respectively. Thus the route data satisfy \eqref{eq:station-gap} with the resource limits stated in Section~\ref{sec:ev-physical}.

Consequently, Theorem~\ref{thm:functional-exact} establishes that Algorithm~\ref{alg:functional-labeling} is exact for all partial-charging instances with daily-rest charging enabled considered in this study, including the corresponding sensitivity experiments. It solves every feasible such instance to optimality and correctly identifies infeasibility otherwise. \ref{app:functional-proofs} gives the proofs of the theorem and the parameter check.

    
    \section{Experimental design} %
    \label{sec:experimental_design}

This section first describes the benchmark instances developed for this study. Each instance specifies a route, its customer locations, and the service time at each stop. We then describe the vehicle and charging infrastructure scenarios used to evaluate these same routes under current and potential future operating conditions. Finally, we introduce the driver-inspired heuristic used for comparison.

The HoS parameters are fixed across all experiments. Based on Regulation (EC) No 561/2006, we limit continuous and daily driving to 4.5 and 9~h, respectively, and require breaks of at least 45~min and daily rests of at least 11~h. We set the elapsed-time limits before a break and a daily rest to 6 and 13~h, respectively.

\subsection{Benchmark instances}

Long-haul freight operations vary substantially in route length, customer distribution, and operating conditions. These characteristics influence how closely BETs can match diesel trucks in total route duration. We therefore construct benchmark routes by varying route length, customer distribution, and
the number of customer stops. Rather than reproducing individual observed routes, the instances represent a broad range of realistic long-haul freight operations and constitute, to the best of our knowledge, the first benchmark set for the long-haul EVTDSP.

The design of the benchmark instances was informed by interviews with freight operators in Scandinavia and Northern Europe. With assistance from the Norwegian Trucking Association (NLF), 28 companies from different regions and transport segments were contacted, of which eight participated. They represented general freight, container, seafood, temperature-controlled, waste, and bulk transport. The interviews highlighted considerable variation in route length, route duration, number of stops, and customer distribution. Customers were often geographically clustered, resulting in routes that combine long intercity movements with shorter local collection and distribution activities. The interviews also emphasized the importance of charging-station availability and the potential gains from coordinating charging with mandatory driver breaks and daily rests.

Routes are classified as {short}, {medium}, or {long}, corresponding to increasing route distances. Short routes span 800--1200~km, medium routes 1500--2500~km, and long routes 3000--4000~km. The base-case electric schedules include 1--2 daily rests on short routes, 2--4 on medium routes, and 5--7 on long routes. For each instance, the total route distance is sampled uniformly from the interval associated with its route class.

Each route contains between one and three industrial clusters, interpreted as groups of geographically proximate customers. Customer visits are clustered around their respective centers, and the first and last long-haul legs are typically the longest. %

Customer stops are generated in two steps. First, one of three customer-count categories is selected: \textit{few} (1--3 customers), \textit{medium} (4--5 customers), or \textit{many} (6--15 customers), and the total number of customers \(N\) is sampled from the corresponding range. Second, customers are allocated among the route clusters, with at least one customer assigned to each cluster. In balanced instances, customers are distributed approximately evenly among clusters. In unbalanced instances, which have at least two clusters, most customers are assigned to one randomly selected cluster and the remainder are distributed among the other clusters. For example, 12 customers across three clusters may be allocated as \([4,4,4]\) in a balanced instance and \([9,2,1]\) in an unbalanced instance. %

Customer locations are then placed within 75~km of their cluster center in either direction along the route, while maintaining local customer-to-customer distances of 30--150~km. This produces long intercity movements between clusters and shorter local movements within them. Service times are linked to the customer-count category: 20--30 minutes per stop for few-customer instances, 10--20 minutes for medium instances, and 5--10 minutes for many-customer instances. Instance names indicate the route class, number of clusters, number of customers, and, where applicable, the allocation variant; for example, \texttt{long\_cl2\_cu5\_Balanced}.

\begin{figure}[htbp!]
    \centering
    \includegraphics[width=0.95\linewidth]{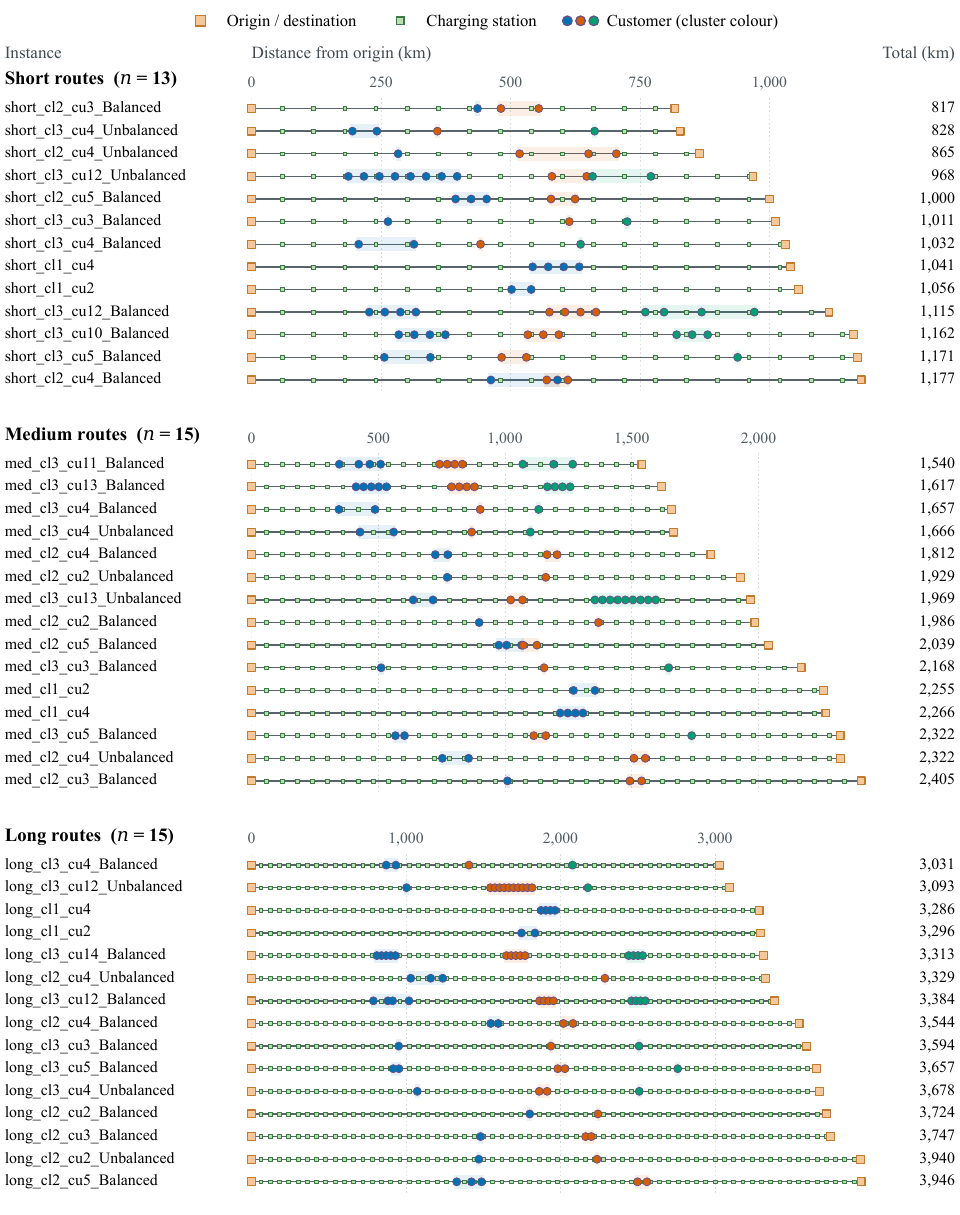}
    \caption{The 43 benchmark routes, grouped by class and by distance within each class, with charging station spacing at 60km.}
    \label{fig:benchmark_routes}
\end{figure}

The 43 benchmark instances cover the route, cluster, and customer classes summarized in Table~\ref{tab:benchmark_structure}. Figure  \ref{fig:benchmark_routes} shows all benchmark routes with at most 60 km between consecutive charging stations. 
\begin{table}[htb]
\caption{Structural design of the benchmark instances.}
\label{tab:benchmark_structure}
\centering
\footnotesize
\setlength{\tabcolsep}{7pt}
\renewcommand{\arraystretch}{1.15}
\begin{tabular}{@{}llll@{}}
\toprule

Route characteristics & Short & Medium & Long \\
\midrule
Route length
& 800--1200 km
& 1500--2500 km
& 3000--4000 km \\

Daily rests (base-case electric schedules)
& 1--2
& 2--4
& 5--7 \\

Sampled customers
& 2--12
& 2--13
& 2--14 \\

\addlinespace[5pt]
Customer characteristics & Few & Medium & Many \\
\midrule
Number of customers
& 1--3
& 4--5
& 6--15 \\

Service time per stop
& 20--30 min
& 10--20 min
& 5--10 min \\

\addlinespace[5pt]
\multicolumn{4}{@{}l}{Cluster characteristics} \\
\midrule
Clusters per route
& \multicolumn{3}{l}{1--3 clusters} \\

Customer distribution across clusters
& \multicolumn{3}{l}{Balanced; unbalanced} \\

\bottomrule
\end{tabular}
\end{table}

\subsection{Vehicle and charging infrastructure scenarios}

A scenario specifies the truck’s battery capacity and energy consumption rate, the charging power available at stations, and the maximum spacing between stations along the route. Table~\ref{tab:scen_par} lists the base setting and the sensitivity values tested for each parameter.
\begin{table}[htbp]
\centering
\caption{Scenario parameter values. The base setting is listed separately for each parameter.}
\label{tab:scen_par}
\footnotesize
\setlength{\tabcolsep}{6pt}
\begin{tabular}{@{}llcl@{}}
\toprule
Parameter & Symbol & {Base setting} & Values tested \\
\midrule
Battery capacity (kWh)           & \(B\)              & 500  & 300, 500, 750, 1000 \\
Energy consumption rate (kWh/km) & \(\alpha\)         & 1.49 & 1.12, 1.49, 2.08 \\
Charging power (kW)              & \(P_{\mathrm{ch}}\) & 350  & 350, 500, 1000 \\
Maximum station spacing (km)     & \(d_{\mathrm{CS}}\) & 60   & 40, 60, 80, 100 \\
\bottomrule
\end{tabular}
\end{table}

The investigated battery capacities span current and announced heavy-duty electric-truck configurations, which range from approximately 360 to 780~kWh \citep{volvofhElectric,mercedesEactros600,volvo2025fhaero}.  %
Charging powers of 350 and 1000~kW represent high-power CCS charging and prospective Megawatt Charging System capabilities, respectively. For example, the Mercedes-Benz eActros~600 supports up to 400~kW with CCS and 1000~kW with MCS \citep{mercedesEactros600}. In our model, these values are treated as constant charging rates; the 1000~kW case should therefore be interpreted as a future scenario. Energy-consumption rates of 1.12, 1.49, and 2.08~kWh/km represent operating conditions ranging from favorable to demanding, around values reported in empirical studies and real-world trials \citep{volvofhElectric,le2025real}. Travel times are calculated using a fixed average speed of {60~km/h}, based on historical data provided by one of the interviewed industry partners.

The maximum charging-station spacing ranges from 40 to 100~km. This range reflects the 2030 targets in EU Regulation 2023/1804 (AFIR): publicly accessible charging sites for heavy-duty vehicles must be available in each direction of travel at intervals of at most 60~km along the TEN-T core network and 100~km along the comprehensive network; including at least two 350~kW charging points on the core network and one on the comprehensive network \citep{eu2023afir}.

Charging stations are inserted separately along each route leg. If a leg is shorter than the selected maximum spacing, one station is placed at its midpoint. Otherwise, stations are distributed such that the distance between consecutive charging opportunities does not exceed the selected spacing. The spacing parameter thus represents an upper bound rather than the exact distance between neighboring stations.

\subsection{Driver-inspired heuristic}
\label{sec:driver_heuristic}

To assess how closely simple operational rules can match the route durations obtained by the functional labeling algorithm, we develop a driver-inspired scheduling heuristic. It constructs a feasible schedule along the prescribed route using the current vehicle and hours-of-service (HoS) state and information about the next charging opportunity. 

The synchronization horizon \(t^{\mathrm{sync}}\) specifies how far in advance the driver may take a mandatory break or daily rest at a charging station. The heuristic
follows four rules:

\begin{enumerate}
    \item \textit{Drive as far as reasonably possible.}
    At a charging station, check whether the battery holds enough energy to reach the next station. If it does, continue unless a break or daily rest is due within \(t^{\mathrm{sync}}\) (Rule 3). Otherwise, stop to charge (Rule 2).
    
    \item \textit{Use a necessary charging stop for a break or rest.}
    When the truck stops to recharge, take a daily rest if one is due within \(t^{\mathrm{sync}}\). Otherwise, take a break.
    
    \item \textit{Take an upcoming break or rest at a charging station.}
    Even if the truck has enough energy to continue, stop and charge if a break or daily rest is due within \(t^{\mathrm{sync}}\). If both are due within this horizon, take the daily rest.

    \item \textit{If needed, take a required break or rest between charging stations.}
    If the driver reaches an HoS limit before reaching the next charging station, take the required break or daily rest before continuing.
\end{enumerate}

At each stop, the truck charges until the break or daily rest ends or the battery is full, whichever comes first. To avoid unnecessary time at the station, charging continues beyond the break or rest only if needed, and only long enough to reach the next charging opportunity. The complete pseudocode is provided in \ref{app:driver_heuristic}.

    \section{Computational results}
\label{sec:Computational Results}

The experiments ran in Python~3.12.16 on a Windows~11 machine with an Intel Core Ultra 7 365 processor and 32~GiB of RAM. For the 43 base-case instances with partial charging, solution times for the exact labeling algorithm ranged from 0.04 to 5.98~s.

\subsection{Conditions for effective electric operation}
\label{sec:results_conditions}

\begin{figure}[htbp]
    \centering
    \begin{subfigure}[t]{0.47\linewidth}
        \centering
        \includegraphics[width=\linewidth]{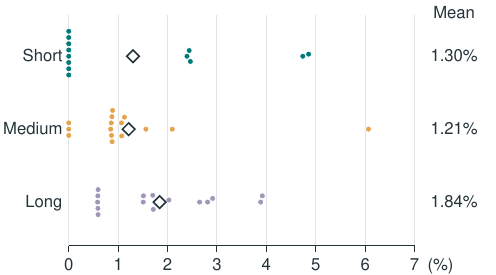}
        \caption{Relative time penalty}
        \label{fig:conditions_base_relative}
    \end{subfigure}\hfill
    \begin{subfigure}[t]{0.47\linewidth}
        \centering
        \includegraphics[width=\linewidth]{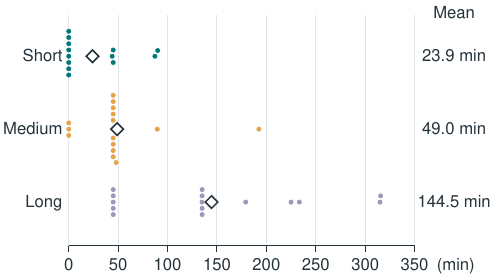}
        \caption{Additional route time}
        \label{fig:conditions_base_additional}
    \end{subfigure}
    \caption{Base-case route-time penalties relative to diesel, by route class. 
    Dots represent instances, diamonds mark the mean.}
    \label{fig:conditions_base}
\end{figure}

\paragraph{Base-case performance}
We compare electric and diesel schedules to quantify the additional route time required for electric operation. The diesel reference is computed using the same labeling algorithm, but with a sufficiently large battery capacity to make the energy constraints nonbinding. Figure~\ref{fig:conditions_base} presents the distribution of relative time penalties and absolute additional route times for each route class.

The mean time penalty is low at 1.46\% across all instances, and eleven instances match the diesel route duration. Several instances nevertheless incur substantially larger delays. On long routes, percentage penalties remain relatively small, but can correspond to several additional hours of route time. These results suggest that electric operation can work well on many routes, but suitability must be assessed individually.

\paragraph{The role of charging synchronization}

\begin{figure}[htbp]
  \centering
  {\footnotesize
    \textcolor[HTML]{E5A34C}{\rule{1em}{.8em}}\, During breaks\quad
\textcolor[HTML]{A195B8}{\rule{1em}{.8em}}\, During daily rests\quad
\textcolor[HTML]{007A78}{\rule{1em}{.8em}}\, Outside breaks and daily rests\par} 
    \smallskip
  \begin{subfigure}[t]{.48\linewidth}
    \centering
    \includegraphics[width=\linewidth]{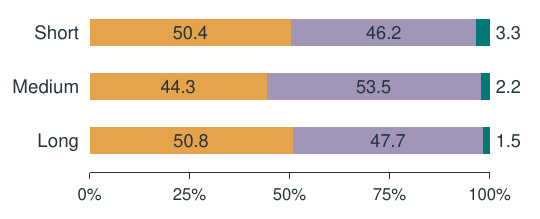}
    \caption{Share of charged energy.}
    \label{fig:charge_split_energy}
  \end{subfigure}\hfill
  \begin{subfigure}[t]{.48\linewidth}
    \centering
    \includegraphics[width=\linewidth]{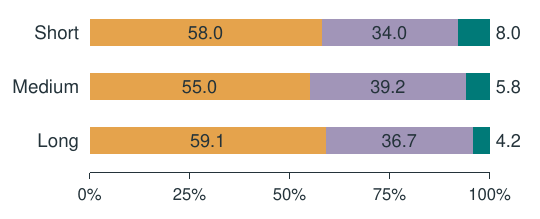}
    \caption{Share of charging stops.}
    \label{fig:charge_split_stops}
  \end{subfigure}
  \caption{Charging by route class and synchronization context.
    }
  \label{fig:charge_split}
\end{figure}

To better understand how charging affects route duration, we examine when charging takes place. Figure~\ref{fig:charge_split_energy} shows the share of energy delivered during breaks, during daily rests, and outside both. Figure~\ref{fig:charge_split_stops} shows the share of charging stops in each of these categories.

We observe that almost all charging is synchronized with a break or daily rest. Breaks account for 48.7\% of charged energy, daily rests for 49.3\%, and charging outside both for just 2.0\%. Daily rests account for 37.1\% of charging stops but almost half of the charged energy. Because daily rests last longer than breaks, trucks can take on more energy per stop.

While very little charging takes place outside breaks and daily rests, electric routes can still take longer because charging may require additional breaks compared with the diesel schedule. Table~\ref{tab:penalty_summary} shows how much of the additional route time comes from these breaks and how much from charging outside breaks and daily rests.
\begin{table}[htbp]
    \centering
    \caption{Sources of additional route time relative to diesel.
    Percentages in parentheses give each source's share of the row total.}
    \label{tab:penalty_summary}
    \small
    \setlength{\tabcolsep}{5pt}
    \begin{tabular}{@{}lcrrr@{}}
        \toprule
        \multirow{2}{*}{Route class}
        & \multirow{2}{*}{\shortstack{Instances with\\extra breaks}}
        & \multicolumn{3}{c}{Mean additional time (min)} \\
        \cmidrule(l){3-5}
        & & Uncovered charging & Extra breaks & Total \\
        \midrule
        Short & 4/13 & 6.6 (28\%) & 17.3 (72\%) & 23.9 \\
        Medium & 11/15 & 10.0 (20\%) & 39.0 (80\%) & 49.0 \\
        Long & 15/15 & 12.5 (9\%) & 132.0 (91\%) & 144.5 \\
        \midrule
        All instances & 30/43 & 9.9 (13\%) & 64.9 (87\%) & 74.7 \\
        \bottomrule
    \end{tabular}
\end{table}
Even when charging fits entirely within a break, it can extend route duration if the driver would otherwise have continued driving. This effect was most pronounced on long routes, where every electric schedule included additional breaks.

\begin{figure}[htbp]
    \centering
    \includegraphics[width=0.95\linewidth]{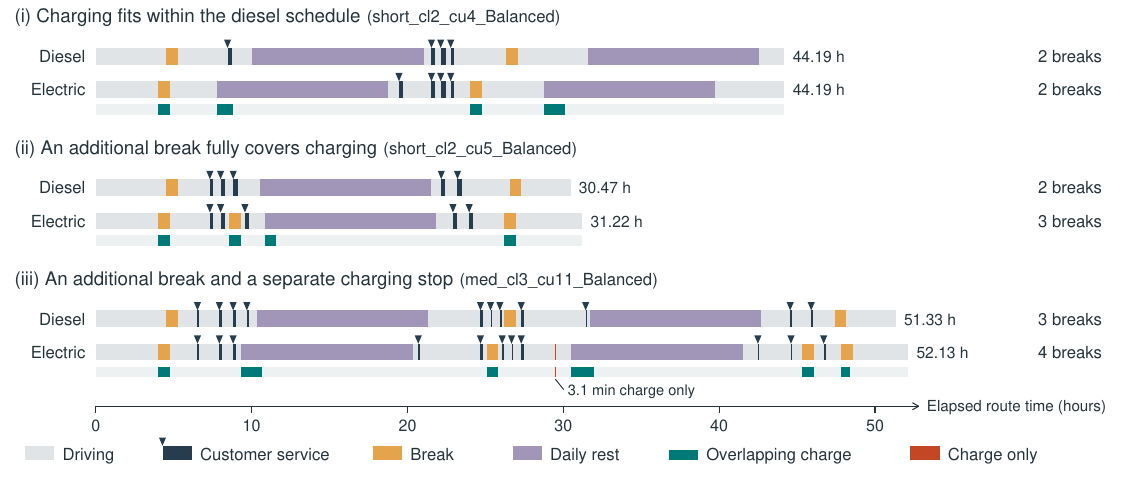}
    \caption{Diesel and electric schedules for three illustrative routes. }
    \label{fig:operations}
\end{figure}

Figure~\ref{fig:operations} shows how the timing of charging affects route duration in three base-case instances.
In (i) and (ii), all charging takes place during breaks or daily rests. Route duration is unchanged in (i), but the electric truck takes one additional 45-minute break in (ii). In (iii), an additional break and a separate 3.1-minute charging stop together extend the route by 48.1 minutes.

\paragraph{Availability of overnight charging}

\begin{figure}[htbp]
    \centering
    \includegraphics[width=0.85\linewidth]{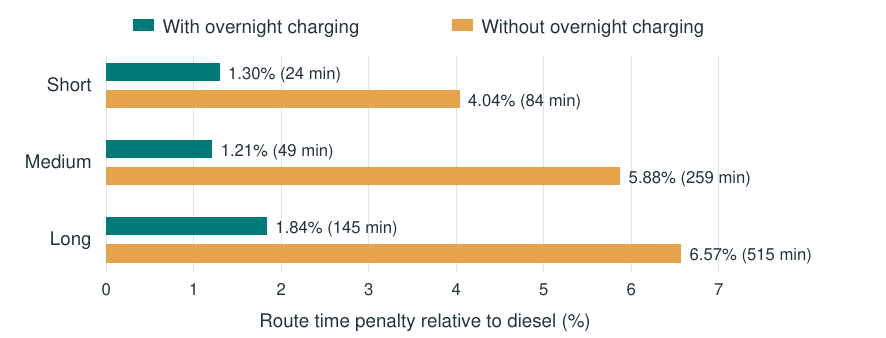}
    \caption{Effect of overnight charging on route duration. Values are averages within each route class, with absolute additional time usage in parentheses. }
    \label{fig:overnight_charging}
\end{figure}

Nearly half of the energy charged in the base case is delivered during daily rests. To assess how much route duration depends on overnight charging, Figure~\ref{fig:overnight_charging} compares the average time penalty relative to diesel with and without overnight charging for each route class.
Removing overnight charging lengthens 42 of the 43 routes and raises the average penalty across all routes from 1.46\% to 5.56\%. The near-diesel performance of the base case therefore depends heavily on charging access at daily-rest locations.

\paragraph{Technology and infrastructure sensitivities}

\begin{figure}[htbp]
    \centering
    \captionsetup{skip=4pt}
    \begin{subfigure}[t]{0.47\linewidth}
        \centering
        \includegraphics[width=\linewidth]{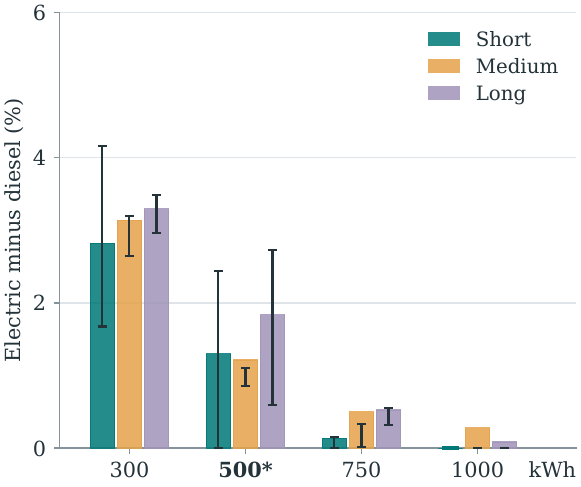}
        \caption{Battery capacity}
        \label{fig:conditions_battery}
    \end{subfigure}\hfill
    \begin{subfigure}[t]{0.47\linewidth}
        \centering
        \includegraphics[width=\linewidth]{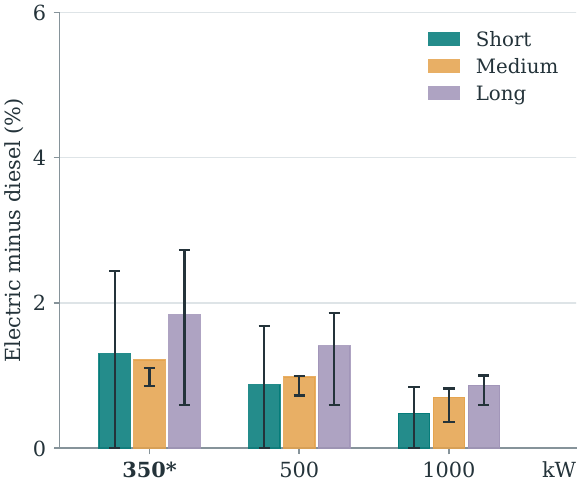}
        \caption{Charging power}
        \label{fig:conditions_power}
    \end{subfigure}
    \smallskip
    \begin{subfigure}[t]{0.47\linewidth}
        \centering
        \includegraphics[width=\linewidth]{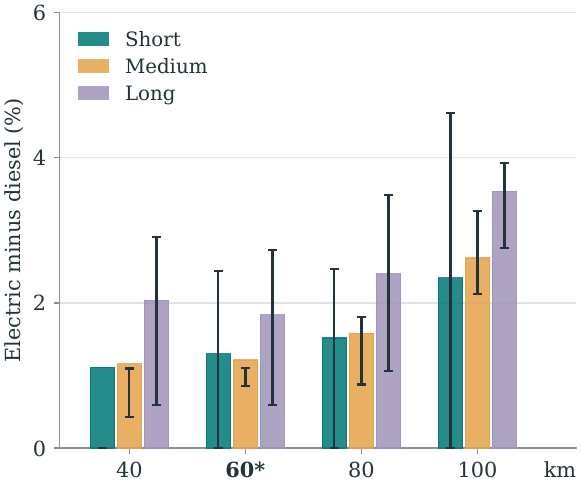}
        \caption{Station spacing}
        \label{fig:conditions_spacing}
    \end{subfigure}\hfill
    \begin{subfigure}[t]{0.47\linewidth}
        \centering
        \includegraphics[width=\linewidth]{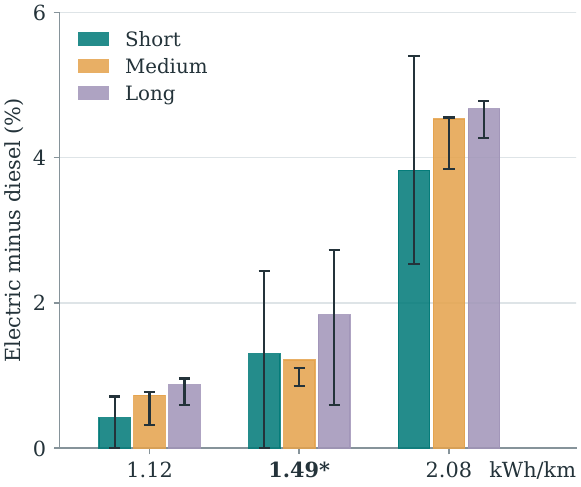}
        \caption{Energy consumption}
        \label{fig:conditions_consumption}
    \end{subfigure}
    \caption{Sensitivity analysis of the additional time relative to diesel. Bars show means, and lines cover the middle 50\% of values across instances. %
    }
    \label{fig:conditions_sensitivity}
\end{figure}

Figure~\ref{fig:conditions_sensitivity} shows the \emph{ceteris paribus} effects of battery capacity, charging power, station spacing, and energy consumption on the route-time penalty relative to diesel. Overnight charging is available throughout.

We observe that battery capacity strongly affects performance. Increasing capacity from 300 to 1000~kWh reduces the mean time penalty from 3.10\% to 0.13\%, with 40 of 43 instances matching diesel duration at the largest capacity. 
Higher charging power provides smaller gains. Increasing power from 350 to 1000~kW reduces the mean penalty from 1.46\% to 0.69\%, while the number of instances matching diesel duration remains at 11. 

Station spacing also matters: increasing the maximum spacing from 60 to 100~km raises the mean penalty from 1.46\% to 2.86\%. The effect of station spacing is not always monotonic. On long routes, the mean time penalty is higher at 40 km spacing (2.04\%) than at 60 km (1.84\%). Because station locations are generated separately for each spacing, even a denser network can shift chargers away from the most suitable break and rest locations.

Finally, higher energy consumption sharply increases time penalties. At 2.08~kWh/km, the mean penalty reaches 4.37\%, compared with 1.46\% at the base consumption of 1.49~kWh/km. For long routes, the additional time relative to diesel rises from 2.4 to 6.1~hours on average. 

\subsection{The value of partial versus full charging}
\label{sec:results_partial_full}

\begin{figure}[htbp]
    \centering
    \includegraphics[width=0.85\linewidth]{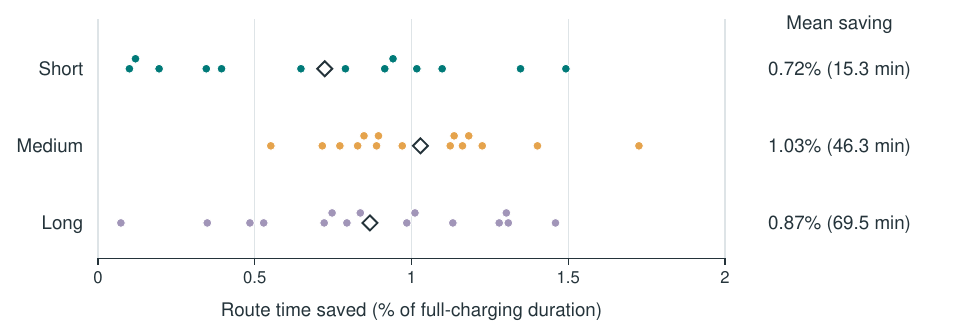}
        \caption{Route time saved by allowing partial charging, as a percentage of full-charging route duration. Dots represent instances, diamonds mark the mean.}
    \label{fig:paired_route_time}
\end{figure}

Figure~\ref{fig:paired_route_time} shows the route time saved by allowing partial charging, expressed as a percentage of the route duration when the truck charges to full capacity at every charging stop.
Partial charging shortens every route in the benchmark. The percentage savings are modest, but on long routes they amount to more than an hour on average.

\begin{figure}[htbp]
    \centering
    \includegraphics[width=0.85\linewidth]{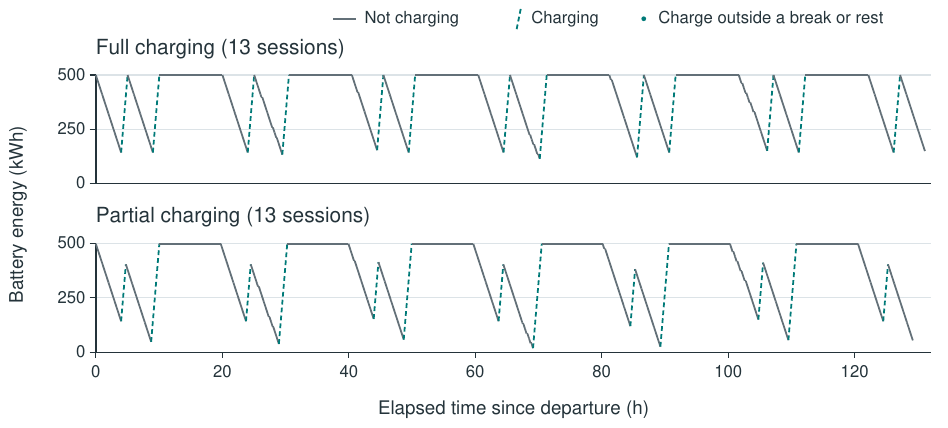}
    \caption{Battery-energy profiles under full and partial charging for \texttt{long\_\allowbreak cl3\_\allowbreak cu12\_\allowbreak Balanced}. }
    \label{fig:charging_example}
    \label{fig:battery_profiles}
\end{figure}

Figure~\ref{fig:charging_example} illustrates how these savings arise by comparing battery-energy profiles for the instance with the largest absolute saving: \verb|long_cl3_cu12_Balanced|. 
Both schedules use 13 charging sessions, seven breaks, and six daily rests. Charging overlaps a break or daily rest in every session. Requiring the battery to reach full capacity prolongs the breaks by a combined 114.8 minutes relative to partial charging, accounting for the entire difference in route duration.

\subsection{Simple scheduling rules}
\label{sec:results_simple_rules}

\begin{figure}[htbp]
    \centering
    \includegraphics[width=0.85\linewidth]{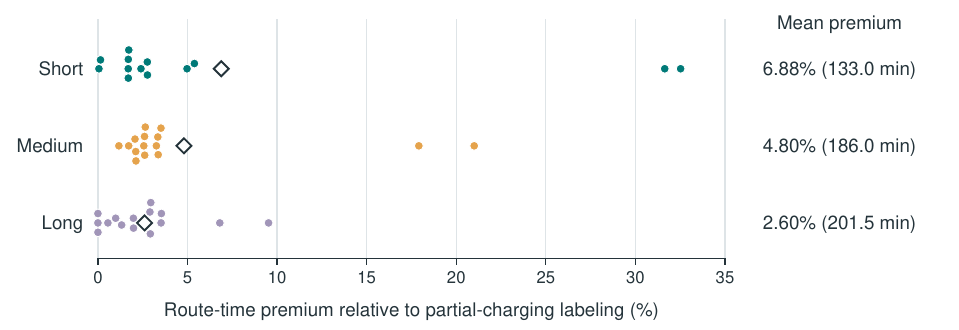}
    \caption{Additional route time of the driver-inspired heuristic relative to the labeling algorithm at a one-hour synchronization horizon. Dots represent instances, diamonds mark the mean.}
    \label{fig:heuristic_premiums}
    \label{fig:overlap_premium}
\end{figure}

We compare the driver-inspired heuristic from  Section~\ref{sec:driver_heuristic} with the labeling algorithm to assess the value of "smart planning". Figure~\ref{fig:heuristic_premiums} shows the heuristic’s route-time premium.
The heuristic produces feasible schedules for all instances, but route durations are on average 4.66\% longer than with the labeling algorithm. 

The distribution is strongly affected by a small number of routes. Six heuristic schedules contain one more daily rest than the corresponding labeling solution. The two largest percentage premiums, 32.5\% and 31.6\%, both occur on short routes and correspond to an additional 11-hour daily rest. These cases illustrate how local scheduling decisions can lead to substantial delays later in the route.

\begin{figure}[htbp]
    \centering
    \includegraphics[width=0.85\linewidth]{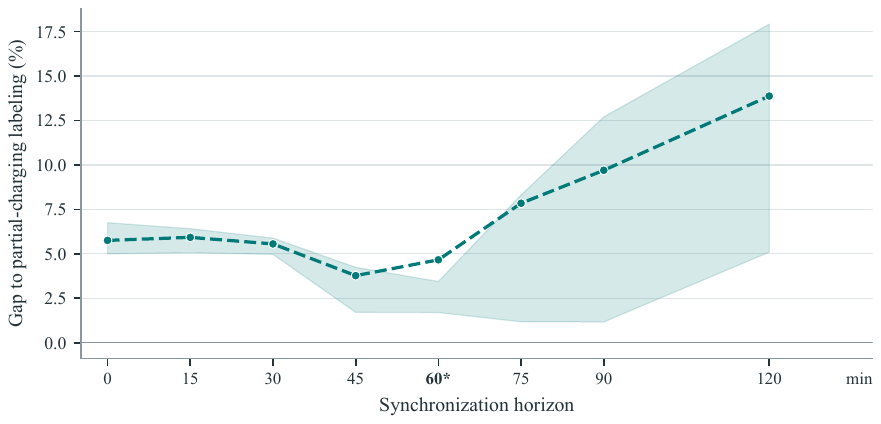}
    \caption{Sensitivity of the driver-inspired heuristic to the synchronization horizon. The line shows the mean route-time premium over partial-charging labeling and the shaded band spans the interquartile range across instances. %
    }
    \label{fig:sync_horizon}
\end{figure}

The synchronization horizon determines how early the heuristic may take an upcoming break or rest at a charging station. A short horizon limits opportunities for early synchronization, while a long horizon allows breaks or rests to be taken well before they become mandatory. Figure~\ref{fig:sync_horizon} shows how the driver-inspired heuristic performs when this parameter is varied from zero to 120 minutes.
Performance is not monotone in the horizon. The mean premium is 5.75\% at zero minutes and reaches its lowest observed value, 3.77\%, at 45 minutes. It then increases to 4.66\% at the base horizon of 60 minutes and 13.87\% at 120 minutes. Variation across routes also increases substantially at the longer horizons. Allowing earlier synchronization is therefore beneficial only up to a point.

\section{Concluding remarks}
\label{sec:concluding_remarks}

This paper examined the operation of BETs on multi-day freight routes, considering how charging can be coordinated with mandatory breaks and daily rests. We used a functional labeling algorithm to jointly schedule charging, mandatory breaks, and daily rests, and evaluated it using benchmark routes constructed based on input from freight operators. We identified conditions under which electric trucks can complete these routes in times close to those of diesel trucks.

At the base settings, representing current vehicle technology and planned charging infrastructure, electric trucks took 1.46\% longer than diesel trucks on average. Nearly all charging was synchronized with breaks and daily rests, meaning that additional breaks accounted for most of the extra route time.
The sensitivity analysis showed that smaller batteries, lower charging power and higher energy consumption significantly increased route times. 
Partial charging yielded modest but consistent time savings over full charging. The driver-inspired heuristic produced a feasible schedule for every instance, but its schedules took 4.66\% longer on average than those computed by the functional labeling algorithm. 

Trucking companies should assess electrification route by route. How closely an electric truck can match the diesel schedule depends on the availability of high-power charging at locations suitable for breaks and daily rests, as well as on the truck’s battery capacity and energy consumption. The methods developed in this paper help operators assess a route’s electrification potential by estimating the additional time required relative to diesel. 

For policymakers and infrastructure providers, the results highlight the importance of charging power and station placement. Higher power allows a truck to charge more energy during a short break. Charging during daily rests provided almost half of the charged energy in our experiments, and removing this possibility roughly quadrupled the mean route-time penalty to 5.56\%. This points to charging at rest areas and truck parking facilities as a priority. Charging station locations matter even on a corridor with closely spaced stations. On long routes, the 60 km layout aligned better on average with drivers’ breaks and daily rests than the denser 40 km layout. Corridor planning should therefore consider where along a route drivers are likely to need a break or daily rest.

The analysis considers prescribed routes under deterministic operating conditions. Travel times and energy consumption are known in advance, and trucks can charge without queuing. Booking a charging slot can make charger availability predictable and support planning before departure. However, if a truck arrives late or has to wait for a charger, the driver may be unable to complete charging during a break or daily rest. Future work could therefore examine how uncertainty in travel times, energy consumption, and charger availability affects schedule performance and reliability.

\section*{Acknowledgments}

Steffen J.S. Bakker's research was supported by the Research Council of Norway through the Norwegian Research Centre for Energy Transition Studies (FME NTRANS, project no.~296205) and TRANSPLAN: A transport system within planetary boundaries (project no.~357443). Odd André Hjelkrem's research was supported by the Research Council of Norway through the Green Platform project MegaCharge (project no.~346825).

\section*{CRediT authorship contribution statement}

\textbf{Steffen J.S. Bakker:} Conceptualization, Data curation, Formal analysis, Funding acquisition, Investigation, Methodology, Project administration, Software, Supervision, Validation, Visualization, Writing -- original draft, Writing -- review \& editing.
\textbf{Mostafa Mohammadi:} Conceptualization, Data curation, Methodology, Software, Validation, Writing -- review \& editing.
\textbf{Magnus Stålhane:} Conceptualization, Methodology, Supervision, Validation, Writing -- review \& editing.
\textbf{Odd André Hjelkrem:} Conceptualization, Data curation, Writing -- review \& editing.
\textbf{Johan Stafseng:} Conceptualization.

\section*{Declaration of Generative AI and AI-assisted technologies in the manuscript preparation process.}

During the preparation of this work, the authors used ChatGPT and Codex (OpenAI) to assist with language and phrasing, algorithm development and implementation, code restructuring, visualization, and the development and refinement of mathematical arguments and proofs. The authors reviewed and edited the AI-assisted material, checked the mathematical arguments, and validated the code and computational results. The authors take full responsibility for the content of this publication.

\bibliography{references} %

\newpage
\appendix

\newpage
\section{Driver-inspired sequential heuristic}
\label{app:driver_heuristic}

\begin{algorithm}[!htbp]
\caption{Driver-inspired sequential heuristic}
\label{alg:driver_heuristic}
\small
\begin{algorithmic}[1]
\Require Prescribed route, battery capacity \(B\), charging power \(P_{\mathrm{ch}}\),
         consumption rate \(\alpha\), CS spacing \(d_{\mathrm{CS}}\),
         synchronization horizon \(t_{\mathrm{sync}}\), policy
         \(p\in\{\textsc{Full},\textsc{Overlap}\}\)
\Ensure Feasible activity schedule or an infeasibility declaration

\State Insert the charging opportunities along the prescribed route
\State Initialize time and HoS counters to zero and \(\mathrm{SOC}\gets B\)

\For{each next route node or charging opportunity \(j\)}
    \While{\(j\) has not been reached}
        \State Set \(\Delta\) to the minimum of the remaining travel time,
               time to the next mandatory break, and time to the next daily rest
        \State Drive for \(\Delta\); update time, SOC, and HoS counters
        \If{an HoS limit binds before reaching \(j\)}
            \State Take a daily rest if required; otherwise take a break
            \Comment{Rule 4}
        \EndIf
    \EndWhile

    \If{\(j\) is a charging station}
        \State Compute energy \(E_{\mathrm{next}}\) needed to reach the next
               charging opportunity or destination
        \State Compute times \(t_B\) and \(t_R\) until a break and daily rest
               become mandatory

        \If{\(\mathrm{SOC}<E_{\mathrm{next}}\)}
            \State Select a daily rest if \(t_R<t_{\mathrm{sync}}\);
                   otherwise select a break
            \State Mark the stop as necessary charging
            \Comment{Rule 2}
        \ElsIf{\(t_R<t_{\mathrm{sync}}\) or \(t_B<t_{\mathrm{sync}}\)}
            \State Select a daily rest if \(t_R<t_{\mathrm{sync}}\);
                   otherwise select a break
            \State Mark the stop as early synchronization
            \Comment{Rule 3}
        \Else
            \State Pass the charging station without stopping
            \Comment{Rule 1}
            \State \textbf{continue}
        \EndIf

        \If{\(p=\textsc{Full}\)}
            \State Set target SOC to \(B\)
        \Else
            \State Set target SOC to the energy obtainable during the selected
                   break or rest
            \State Increase target SOC to \(E_{\mathrm{next}}\) if required
        \EndIf

        \If{a break and its excess charging time violate the daily elapsed limit}
            \State Replace the break by a daily rest
        \EndIf
        \State Perform charging and the selected break or rest concurrently

    \Else
        \If{service at \(j\) would violate an HoS elapsed-time limit}
            \State Take the required break or daily rest
        \EndIf
        \State Perform service at \(j\)
    \EndIf
\EndFor

\State \Return schedule if valid; otherwise report that no feasible schedule was found
\end{algorithmic}
\end{algorithm}

\newpage
\section{Proofs}\label{app:functional-proofs}

\begin{proof}[Proof of Proposition~\ref{prop:virtual_driving}]
Let $g(S)=\min_{r\in\RH}\{t_r-T_k^r(S)\}$ and $\ell=T_k^{\tnext}$. Feasibility and the definition of $\Delta$ give $0\le\delta(S)=\min\{\ell,g(S)\}\le\Delta\le\ell$. At the common position,
\[
 \omega(S)=\max\{0,\Delta-g(S)\}=\Delta-\delta(S).
\]
If $g(S)\ge\ell$, then $\delta(S)=\Delta=\ell$ and both sides are zero. Otherwise, $\delta(S)=g(S)$ gives the equality directly. Driving updates are additive, so reversing $\omega(S)$ after the common drive leaves exactly $\Delta-\omega(S)=\delta(S)$ driving hours. Applying the interruption and restoring $\omega(S)$ gives the stated identity.
\end{proof}

\begin{proof}[Proof of Proposition~\ref{prop:functional_structure}]
Starting a leg translates the energy argument; driving and visits add constants to the relevant resources. These operations preserve \eqref{eq:functional_representation}. With coefficients $a_r,b_r$ after the common drive, \eqref{eq:omega} gives
\[
 \omega(S)=\max\{a_\omega,b_\omega+\rho S\},\qquad
 a_\omega=\max\{0,\max_{r\in\RH}(a_r-t_r)\},\qquad
 b_\omega=\max_{r\in\RH}(b_r-t_r).
\]
A modified interruption assigns $\omega$ to reset resources and preserves or adds constants to the others. Restricting the energy interval also preserves the form. Induction completes the proof.
\end{proof}

\begin{proof}[Proof of Proposition~\ref{prop:charging_segments}]
By Proposition~\ref{prop:functional_structure}, a residual-driving function has at most one interior breakpoint. If no daily rest occurs after the previous station, the two rest-related resources remain affine. Otherwise, the last daily rest assigns the same residual-driving function to both; later breaks add only a constant to daily elapsed time, so they preserve this shared breakpoint. Similarly, the break-related resources are affine until their first reset, and their last break or rest assigns them the same function. Starts translate breakpoint energies equally, while driving and service add constants. Each pair therefore contributes at most one distinct interior breakpoint.
\end{proof}

\begin{proof}[Proof of Proposition~\ref{prop:slope_invariant}]
The assumptions imply both inequalities immediately after charging. Starts, driving and service preserve slopes. On any affine subinterval, the maximum defining $\omega$ has slope zero or the slope of a regulatory resource, hence at most $\beta^{\eer}$. A modified break assigns $\omega$ to both break-related resources and leaves the daily-resource slopes unchanged. A modified rest assigns $\omega$ to all four resources. Thus both inequalities hold by induction.
\end{proof}

\begin{proof}[Proof of Proposition~\ref{prop:affine_charging}]
Fix $y<B$. By \eqref{eq:mf-out}, the admissible arrival interval is $[L,\min\{U,y-h/\rho\}]$, and additional charging takes $\rho(y-x)-h$. Departure time has slope $\rho-\rho=0$ in $x$; driving-resource slopes are $\beta^d$, non-reset elapsed-time slopes are $\beta^e-\rho$, and reset resources are zero. If a driving slope is $\rho$, condition~\eqref{eq:mf-compat} makes every non-reset elapsed slope $\rho$. All outgoing resources are then nondecreasing in $x$, so $L$ is a joint minimizer. Otherwise, all are nonincreasing, giving the upper endpoint $\min\{U,y-h/\rho\}$.

For $y=B$, every $x\in[L,U]$ is admissible. Below $B-h/\rho$ the same slope calculation applies; above it, additional charging time is zero and all outgoing values are nondecreasing in $x$. A rising driving resource therefore still gives $L$. Otherwise, the values are nonincreasing below the threshold and nondecreasing above it, giving the threshold clipped to $[L,U]$. These minima are attained because the endpoints retain the stated overlap option. A joint minimizer satisfies the outgoing resource limits whenever any arrival choice does.

For the induction between stations, an incoming ordering $\beta^{\eeb}\le\beta^{\eer}$ is also preserved. On a branch with fixed $x^*$, driving resources are constant and non-reset elapsed-time resources have slope $\rho$ in $y$. On a branch with $x^*(y)=y-h/\rho$, additional charging time is zero: driving resources were already constant and elapsed-time slopes are inherited. Break overlap resets only the break-related pair; rest overlap resets all four resources. Thus the elapsed-time ordering holds in both cases. Route time has slope $\rho$ on every outgoing interval of positive length. A singleton arrival uses the fixed-energy calculation, and $y=B$ is retained separately.
\end{proof}

\begin{proof}[Proof of Proposition~\ref{prop:charging-coverage}]
With rest overlap, no elapsed-time resource remains in \eqref{eq:mf-compat}. With break overlap, Proposition~\ref{prop:slope_invariant} guarantees the condition for $\eer$. Without overlap, its inequalities leave only $\beta^{\ddr}=\rho$ and $\beta^{\eeb}=0$ as a violation. The previous charging extension produced constant driving-resource functions, so a modified daily rest must have changed the slope of $\ddr$. Since the last such rest assigned the same function to all four resources, at least one later break is needed to give $\eeb$ a different slope. Both interruptions lie between the previous and current stations.

Fix an arrival energy and let $m\ge1$ breaks follow its last daily rest. From that rest to the station, driving and driving plus service are bounded by $D_g$ and $D_g+V_g$. Condition~\eqref{eq:station-gap} therefore permits driving and service without another interruption; the daily limits are weaker than these two bounds. Taking one break at the station instead of the $m$ earlier breaks reduces route time and daily elapsed time by $(m-1)\tbr$, leaves daily driving and energy unchanged, and resets both break-related resources. The final break fits within the daily elapsed-time limit because its value is no larger than at the original feasible arrival. Earlier service is allowed because there are no time windows.

The ordinary arcs generate this continuation from the label after the last rest. For the chosen energy, even its residual driving is feasible under \eqref{eq:station-gap}. On each subsequent leg, direct driving to the next route node is feasible. The maximum in \eqref{eq:delta_functional}, capped at that node, therefore reaches it. Visits and starts to fit repeat this step through any customers. At the station, the break has zero residual driving; a zero drive connects fit to dull if needed. The chosen energy survives every feasibility check. If a label is dominated, a schedule in the dominating label has no larger resources and at least as much energy at the same position, so it can follow the same direct continuation. Matching overlap options preserve the final station break.

The resulting arrival has break overlap and satisfies \eqref{eq:mf-compat}. It can reach each original departure energy, or a higher one through free charging, with no more additional charging time. Proposition~\ref{prop:affine_charging} preserves this improvement jointly for all resources. The argument holds for every incoming energy, including separately retained boundary energies; several ordinary labels may together cover the interval.
\end{proof}

\begin{proof}[Proof of Theorem~\ref{thm:functional-exact}]
\emph{Interruption locations.} Start from a feasible schedule on a leg and let $\delta$ be its maximum direct drive. There is no service or charging inside the leg. In any feasible continuation, replace the interruptions up to that position by one daily rest there if they include a rest, or one break if they include only breaks. Direct driving to $\delta$ is feasible by definition. At the same position, the replacement has no larger time or regulatory resources: a rest resets all four, while a break resets two and does not increase either daily resource. Repeating this argument shows that first binding limits and route-node boundaries suffice. An interruption immediately after station charging can precede and overlap it with no worse resources or time, so no station-to-dull start arc is needed.

\emph{Common positions.} Fix an energy and write $c^r$ for its regulatory resource values at the common position. The available driving $\sigma$ starts at a feasible point and satisfies
\begin{equation}
 0\le c^r-\sigma\le t_r\quad r\in\RH,\qquad \sigma\ge0.
 \label{eq:appendix-prefix}
\end{equation}
Driving adds equally to $c^r$ and $\sigma$. A modified rest sets both to $\omega$; a modified break does so for the break-related pair, and its placement tests preserve the bounds for the daily resources. Positive service and charging reset $\sigma$ only at a feasible point. Thus \eqref{eq:appendix-prefix} is invariant.

Reversing $\omega=\max\{0,\max_{r\in\RH}(c^r-t_r)\}$ driving hours reaches the first binding limit within this available driving, or the current position if no limit binds. The guard $\omega\le\sigma$ prevents crossing earlier activities. The choice of $\Delta$ advances the common position at least to each schedule's next binding limit, unless the leg ends first; a limit already passed requires no additional drive. The modified extensions insert the interruption at its actual location. Further driving extensions, possibly of zero length, and modified interruptions insert any additional interruptions in order. Visit and service checks ensure feasibility before the schedule leaves the leg.

\emph{Dominance.} Consider the schedules compared in labels $A$ and $C$ by \eqref{eq:ev-dom}. Reversing $\sigma_C$ driving hours reaches a point within $A$'s available driving because $\sigma_A\ge\sigma_C$. At that point,
\[
 0\le c_A^r-\sigma_C\le c_C^r-\sigma_C\le t_r\qquad r\in\RH.
\]
The first inequality follows from $c_A^r\ge\sigma_A$ in \eqref{eq:appendix-prefix}; the others follow from resource dominance and $C$'s invariant. Hence $A$ has a feasible partial schedule there with no larger time or resources and at least as much energy. It can perform the driving and interruptions needed by $C$, then its continuation, with no greater charging time. The preceding location argument gives a representative using the algorithm's extensions. Matching overlap options preserve synchronization. Thus dominance also applies when the common-position values are provisional.

\emph{Charging.} The first station is reached from singleton-energy labels, whose charging choices are represented directly. The proof of Proposition~\ref{prop:affine_charging} shows that charging produces constant driving resources, ordered elapsed-time slopes and route-time slope $\rho$ on non-singleton intervals. Non-charging extensions preserve the route-time slope, and Proposition~\ref{prop:slope_invariant} gives the regulatory slope ordering. At the next station, Proposition~\ref{prop:affine_charging} therefore covers every compatible interval. Proposition~\ref{prop:charging-coverage} covers every incompatible interval through an ordinary continuation from before that station. Endpoints with different overlap options are retained separately. Induction over stations, together with the preceding dominance argument, preserves a schedule no worse than any feasible schedule.

\emph{Termination and optimality.} Every activity cycle contains an interruption of at least $\tbr>0$ hours. The finite horizon bounds their number; the route has finitely many nodes and each extension produces finitely many intervals. Hence the search terminates. All extensions add nonnegative time, so current route time plus remaining driving and service bounds every completion from below. A better schedule than the first selected destination would therefore still have a label with a smaller bound awaiting extension. This is impossible under the selection rule. Every accepted schedule passes the physical feasibility checks; if no destination survives, completeness implies infeasibility.
\end{proof}

\paragraph{Sufficient parameter check.}
The experiment generator places at least one station on each customer leg: at its midpoint when there is only one, and at intervals of $d_{\rm CS}/v$ driving hours otherwise. The first and last stations are therefore within $d_{\rm CS}/v$ hours of the adjacent customers. Consecutive stations on the route enclose at most $2d_{\rm CS}/v$ driving hours and one customer service. Thus $D_g\le2d_{\rm CS}/v$ and $V_g\le s_{\max}$, so \eqref{eq:station-gap-parameters} implies \eqref{eq:station-gap}.

\begin{proposition}[Preservation of a common breakpoint]\label{prop:breakpoint_preservation}
Suppose all four regulatory resources have the form $c_r+\rho\max\{0,S-S^{\mathrm{bp}}\}$ with the same interior breakpoint $S^{\mathrm{bp}}$. If a driver limit determines the common increment, an immediately following modified break or rest preserves this breakpoint, provided it remains inside the surviving energy interval.
\end{proposition}
\begin{proof}
Write $g(S)=\rho\max\{0,S-S^{\mathrm{bp}}\}$. After the common drive,
$\omega(S)=\max\{0,c+g(S)\}$ with $c=\max_{r\in\RH}(c_r+\Delta-t_r)$. At the lower endpoint, $g=0$. When a driver limit determines a positive $\Delta$, the largest excess $c$ is zero; if that limit already binds or is exceeded and $\Delta=0$, then $c\ge0$. Thus $\omega=c+g$ in either case. Reset resources receive this function, and the others receive only constant additions, so all retain the breakpoint $S^{\mathrm{bp}}$.
\end{proof}

\end{document}